\documentclass[lettersize,journal]{IEEEtran}
\usepackage{amsmath,amsfonts,amssymb}
\usepackage{array}
\usepackage{textcomp}
\usepackage{stfloats}
\usepackage{url}
\usepackage{verbatim}
\usepackage{graphicx}
\usepackage{cite}
\usepackage{textcomp}
\usepackage{xcolor}
\usepackage[noend]{algpseudocode}
\usepackage{subfigure}
\usepackage{amsthm}

\usepackage{hyperref}
\usepackage{comment}
\usepackage{array}
\usepackage{bm}
\usepackage{bbding}
\usepackage{booktabs}
\usepackage{makecell}
\usepackage[frozencache,cachedir=.]{minted}
\usepackage{xcolor}
\usepackage{color}
\usepackage{amsmath}
\usepackage{blindtext}
\usepackage{enumitem}
\usepackage{blindtext}
\usepackage{subfigure}
\usepackage{multirow}
\usepackage{array}%
\usepackage{footmisc}
\usepackage{comment}
\usepackage{stfloats}
\usepackage{cleveref}
\usepackage{setspace}
\usepackage{caption}
\usepackage{amssymb}
\usepackage{booktabs}
\usepackage{makecell}
\usepackage[noend]{algpseudocode}
\usepackage[linesnumbered,lined,commentsnumbered,ruled]{algorithm2e}
\def\BibTeX{{\rm B\kern-.05em{\sc i\kern-.025em b}\kern-.08em
    T\kern-.1667em\lower.7ex\hbox{E}\kern-.125emX}}

\SetAlFnt{\footnotesize}

\newcommand{\addData}{\textcolor{black}}

\newcommand{\system}{ScaleWeave\xspace}

\renewcommand{\algorithmiccomment}[1]{{\color{cyan}$\triangleright$\ \textit{#1}}}

\SetKwInput{KwInput}{Input}     
\SetKw{KwAll}{all\ }
\SetKw{KwAny}{any\ }
\SetKwInput{KwOutput}{Output} 
\SetKwProg{Fn}{Function}{:}{end}
    
\begin{document}

\title{\emph{\system}: Unified 2D Scaling for Large Model Training in Scale-up Domains\\

}


\author{\IEEEauthorblockN{Zhiyi Yao, Leyi Ye, Yuedong Xu, Zizhong Chen}

\thanks{Manuscript created in November, 2026. Zhiyi Yao and Leyi Ye are with College of Future Information Technology, Fudan University; Yuedong Xu is with College of Computer Science and Artificial Intelligence, Fudan University (e-mail: ydxu@fudan.edu.cn); Zizhong Chen is with the University of California, Riverside.}
}

\maketitle

\begin{abstract}

Scale-up domains are emerging as a promising foundation for large model development, as they interconnect tens to hundreds of GPUs through ultra-high-bandwidth fabrics.
However, existing intra-scale-up parallel strategies, like TP and EP, suffer from communication inefficiency, which makes them scale poorly as the GPU count grows in scale-up domains. 
Through analysis of 2D TP, we find that the 2D parallelisms, which seem less attractive in small GPU domains, can potentially become the most scalable choices in large scale-up domains due to their communication scaling advantages.
Based on this insight, we present \system, a unified two-dimensional scaling framework for modern large model training in the scale-up domain. 
To efficiently support sparse models like MoE, \system introduces 2D ETP, novel 2D parallel mechanisms that extend 2D scaling beyond dense models.
To make 2D parallelism practical in automated training systems, \system further proposes a unified abstraction over mesh layout, dataflow, and nested composition, with a communication-driven reduction policy that makes existing parallel search frameworks compatible with a much richer 2D configuration space. 
Furthermore, \system leverages the structural properties of 2D execution to improve runtime efficiency by dependency-decoupled communication overlap and cross-row MoE rebalancing. 
Experimental results on a 64-GPU scale-up domain show that \system can improve training throughput by up to \addData{$1.53\times$} and reduce iteration time by up to \addData{40.6\%} across both dense and sparse models.

\end{abstract}



\section{Introduction}

The rapid growth of large language models has made efficient training increasingly dependent on large-scale GPU infrastructures~\cite{DBLP:conf/sigcomm/LuGFHZLHLXSMPLL25, DBLP:conf/nsdi/YaoHMJLXHLCLHWZ25, DBLP:conf/nsdi/JiangLZHCZPLXNJ24, DBLP:conf/sigcomm/QianXCGXGFSZMWW24}. While traditional data center networks remain essential for scaling across machines, recent hardware advances are also driving the emergence of large scale-up domains, which interconnect tens to hundreds of GPUs with ultra-high-bandwidth fabrics~\cite{NVL72, AWSTrainium, DBLP:conf/hotchips/JouppiL25, DBLP:journals/corr/abs-2506-12708, DBLP:conf/sigcomm/ShouLNM0JLXLCY025}. These domains provide a GPU-centric communication substrate with much higher bandwidth than conventional server-centric networks, creating new opportunities for distributed execution mechanisms that were previously too communication-intensive to scale efficiently. As modern LLM training is dominated by massive data movement across GPUs~\cite{DBLP:conf/sigcomm/QianXCGXGFSZMWW24}, scale-up domains are becoming a promising foundation for improving the efficiency of large model development.

Among existing intra-scale-up parallel strategies, tensor and expert parallelism (TP~\cite{10.5555/3327546.3327703, DBLP:conf/sc/NarayananSCLPKV21} and EP~\cite{DBLP:conf/iclr/GShard, DBLP:journals/jmlr/SwitchTransformers}) are particularly efficient because they directly exploit high-bandwidth GPU interconnects~\cite{DBLP:conf/sigcomm/ShouLNM0JLXLCY025, DBLP:journals/corr/abs-2105-14450}. However, our study shows that neither strategy scales well as the GPU count grows in a large scale-up domain. TP is fundamentally limited by poor communication scalability, while EP is constrained by severe load imbalance~\cite{DBLP:conf/ppopp/FasterMoE, DBLP:conf/sigcomm/LiuWJ23} that prolongs both communication and computation on straggling GPUs. As a result, simply enlarging the scale-up domain does not translate into proportional training gains under existing parallel strategies (\cref{sec: motivation/tp} \& \cref{sec: motivation/imbalance ep}).

To better exploit large scale-up domains, we revisit two-dimensional scaling, e.g., 2D TP~\cite{10177476, 10.1145/3620666.3651357}. Our key observation is that the tradeoff between 1D and 2D parallelism changes fundamentally at large scale. Although 2D parallelism can be less attractive in small GPU domains because of its larger constant communication cost, its communication pattern scales much better as the number of GPUs grows. By restricting communication to GPU rows or columns rather than spanning the full device set, 2D scaling becomes increasingly favorable in modern scale-up domains. This insight also suggests a broader direction beyond 2D TP itself: in large scale-up domains, scalable parallel strategies should restructure communication into lower-dimensional GPU subgroups (\cref{sec: motivation/opportunity}).

Motivated by this insight, we present \system, a unified 2D scaling framework for novel LLM training in the scale-up domain. \system is designed to address three key challenges that prevent 2D parallelism from being broadly practical today. First, existing 2D parallelism techniques are largely designed for dense models and do not naturally extend to sparse MoE architectures. Second, introducing multiple 2D parallelisms significantly enlarges the parallel configuration space, making it difficult for existing automatic parallelization frameworks to express and search these configurations effectively. Third, even with a good static plan, runtime execution can still be limited by blocked communication and routing-induced imbalance, both of which reduce effective overlap and degrade end-to-end throughput (\cref{sec: system overview}).

To address these challenges, \system makes three designs. First, it introduces 2D ETP, a new 2D parallel mechanism for MoE layers that extends the principle of row- and column-restricted communication beyond dense TP. 2D ETP reduces the communication scope of data dispatch and weight gathering, improving balance relative to naive EP. Meanwhile, it can cooperate with 2D TP through a lightweight layout transformation, allowing dense attention layers and sparse MoE layers to operate under a unified 2D execution model (\cref{sec: 2D ETP Design}). Second, \system proposes a unified abstraction for 2D parallelism based on \textit{MeshLayout}, \textit{Dataflow}, and \textit{ParallelGroup}. This abstraction exposes the key execution choices of 2D parallelism in a structured form and enables a communication-driven reduction policy that shrinks the enlarged 2D search space into a planner-compatible subspace. As a result, existing parallel search frameworks~\cite{DBLP:conf/osdi/ZhengLZZCHWXZXG22} can be reused to optimize a much richer family of 2D configurations (\cref{sec: Unified Parallelism Abstraction}). Third, \system introduces runtime communication optimization mechanisms, including a dependency-decoupled overlapping schedule and a cross-row MoE rebalancing method, to reduce blocked execution and suppress routing-induced stragglers during 2D execution (\cref{sec: Runtime Communication Optimization}).

We implement \system on top of a modern LLM training stack and evaluate it on a 64-GPU scale-up domain~\cite{DBLP:journals/corr/abs-2506-12708}. Our results show that \system consistently improves the efficiency of both dense and sparse model training by better exploiting the structural communication advantages of 2D scaling. Across various models, \system improves training throughput by up to \addData{$1.53\times$} and reduces iteration time by up to \addData{40.6\%} (\cref{sec:evaluation}). 

\noindent \textbf{Contributions.} Our main contributions are summarized as follows:
\begin{itemize}[leftmargin=0.4cm, itemsep=1pt]
\item We show that large scale-up domains fundamentally change the scalability tradeoff of intra-scale-up parallelism, making 2D scaling a more suitable design direction than conventional 1D TP and EP at large GPU counts.

\item We design new 2D parallel mechanisms for sparse models, introducing multiple dataflows that restructure expert and activation communication over a 2D GPU mesh to improve scalability and mitigate load imbalance.

\item We present \system, a unified 2D scaling framework that makes 2D parallelism practical in the scale-up domain through unified abstraction, automated search, and runtime communication optimization.
\end{itemize}

\section{Background}
\label{sec: background}

\subsection{Scale-up domain}

Training and deploying current models, especially large language models, can involve thousands of AI-specific accelerators such as GPUs~\cite{DBLP:conf/nsdi/JiangLZHCZPLXNJ24, DBLP:conf/nsdi/YaoHMJLXHLCLHWZ25}. To harness GPU clusters at this large scale without sacrificing GPU utilization, existing data centers employ high-performance and reliable network techniques like Remote Direct Memory Access (RDMA) for efficient inter-GPU communication. However, inherent throughput and latency limitations constrain the scalability of conventional data center networks, especially for rapidly evolving large model development~\cite{DBLP:conf/asplos/KumarAS25, DBLP:conf/sigcomm/ShouLNM0JLXLCY025}. To consistently scale the GPU clusters with a better resource utilization, large scale-up domains have emerged as an elegant solution, providing TBps-level inter-GPU transmission bandwidth. 

\begin{figure}  
\centering
\includegraphics[width=0.9\linewidth]{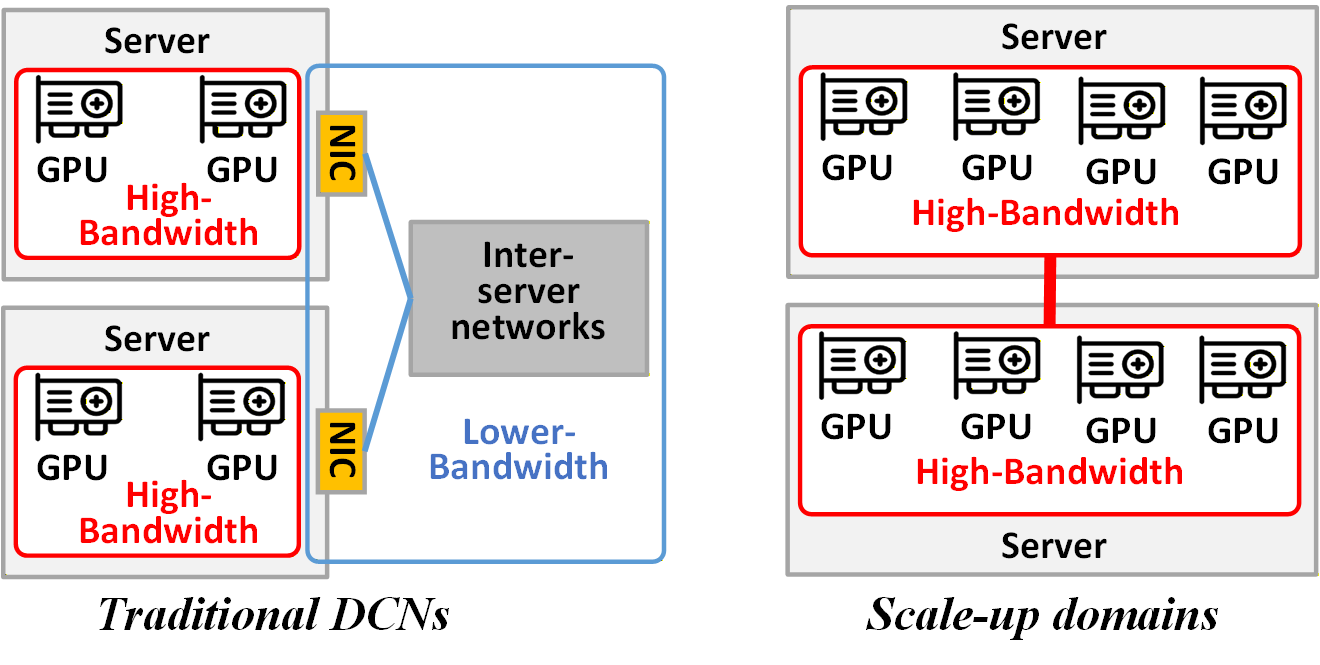}
\caption{Scale-up domain provides large high-bandwidth interconnects for GPUs.}
\label{fig:Domian shift}
\end{figure}

A large scale-up domain\footnote{also called high bandwidth domain~\cite{DBLP:conf/sigcomm/ShouLNM0JLXLCY025}.} typically leverages ultra-high-bandwidth, low-latency inter-connections that directly serve tens to hundreds of GPUs~\cite{NVL72, AWSTrainium, DBLP:conf/hotchips/JouppiL25, DBLP:journals/corr/abs-2506-12708}. For example, NVIDIA extends its NVLink domain to support up to 72 GPUs~\cite{NVL72}, equipping each GPU with 1.8 TBps of bidirectional bandwidth. Meanwhile, CloudMatrix~\cite{DBLP:journals/corr/abs-2506-12708} develops high-speed memory-bus interconnects with optical switching to achieve up to 392 GBps bandwidth per GPU for 384 GPUs. 
Similarly, superpods like AWS Trainium 2~\cite{AWSTrainium} and Ironwood~\cite{DBLP:conf/hotchips/JouppiL25} expand this scale to encompass hundreds or thousands of GPUs. As shown in Figure \ref{fig:Domian shift}, scale-up domains provide a GPU-centric interconnection compared to traditional server-centric networks. Benefiting from the high bandwidth, these domains allow significantly more GPUs to leverage GPU-efficient and throughput-optimized distributed computing mechanisms, which usually rely on large data exchange.

\subsection{Intra scale-up parallelism}

Contemporary high-efficiency LLM training frameworks leverage diverse parallelism strategies to coordinate large-scale GPU clusters while maximizing system throughput~\cite{DBLP:conf/sc/NarayananSCLPKV21, 10.1145/3394486.3406703, 10.1145/3605573.3605613}. These strategies partition distinct components of model training across GPUs and utilize optimized collective communications to minimize coordination overhead. For example, data parallelism~\cite{10.5555/2999134.2999271, Rajbhandari2019ZeROMO} distributes input data batches across GPUs for concurrent computation, employing \texttt{All-Reduce} communication to synchronize gradients. These parallelism strategies can be combined to enhance training throughput and memory efficiency.
For instance, popular parallelisms like data parallelism (DP), tensor parallelism (TP)~\cite{10.5555/3327546.3327703, DBLP:conf/sc/NarayananSCLPKV21} and pipeline parallelism (PP)~\cite{DBLP:conf/nips/GPipe, DBLP:conf/sosp/PipeDream} are widely adopted concurrently to perform 3D-parallel training~\cite{DBLP:conf/sosp/HotSPa, DBLP:journals/tpds/Merak}.
Expert parallelism (EP)~\cite{DBLP:conf/iclr/GShard, DBLP:journals/jmlr/SwitchTransformers} can be integrated to further accelerate training for Mixture-of-Experts (MoE) architectures. Furthermore, sequence parallelism (SP)~\cite{jacobs2023deepspeedulyssesoptimizationsenabling, MLSYS2023_80083951} and context parallelism (CP)~\cite{liu2024ringattention, 10.1145/3605573.3605613} address memory constraints in long-context LLM scenarios by partitioning input sequences.

Among these parallelism strategies, TP and EP demonstrate greater potential for leveraging scale-up architectures due to their dependence on high-bandwidth data transmission~\cite{DBLP:conf/sigcomm/ShouLNM0JLXLCY025}. Specifically, model weights in TP are partitioned across GPUs. During forward and backward propagation, each GPU independently calculates partial activations using its local weight partition. To maintain computational integrity, all GPUs subsequently engage in an \texttt{All-Reduce} after each TP layer to synchronize outputs. This communication resides on critical execution paths and exhibits high sensitivity to network bandwidth constraints, particularly given the substantial activation volumes characteristic of contemporary LLM training.
EP extends this paradigm by partitioning both model weights and input data samples. Each GPU computes partial outputs based on its assigned weight subset, necessitating \texttt{All-to-All} communications to exchange and redistribute input and intermediate activations. Consequently, activation transmission similarly dominates EP's performance profile. The TBps-scale bandwidth inherent to scale-up domains renders TP and EP potentially optimal and widely-used strategies for maximizing training throughput.

\section{Motivation}
\label{sec: motivation}

{\color{black}
In this section, we present key observations from deploying large-scale TP and EP within scale-up domains. After that, we briefly analyze a feasible solution, i.e., two-dimensional parallelism, and our opportunities for better exploiting the capabilities of modern scale-up domains for LLM training.
To clearly show the observations, we conduct our experiments in a representative scale-up domain with 64 GPUs. Details of our testbed can be referred to \cref{sec:evaluation}.
}

\subsection{Poor scaling of tensor parallelism}
\label{sec: motivation/tp}
\begin{figure}
\centering
  \hspace{-0.3cm}
 \subfigure[Weak scaling throughput.]{
   \label{fig: motivation/tp_scaling}
  \begin{minipage}{.22\textwidth}
  \centering
    \includegraphics[scale=0.2]{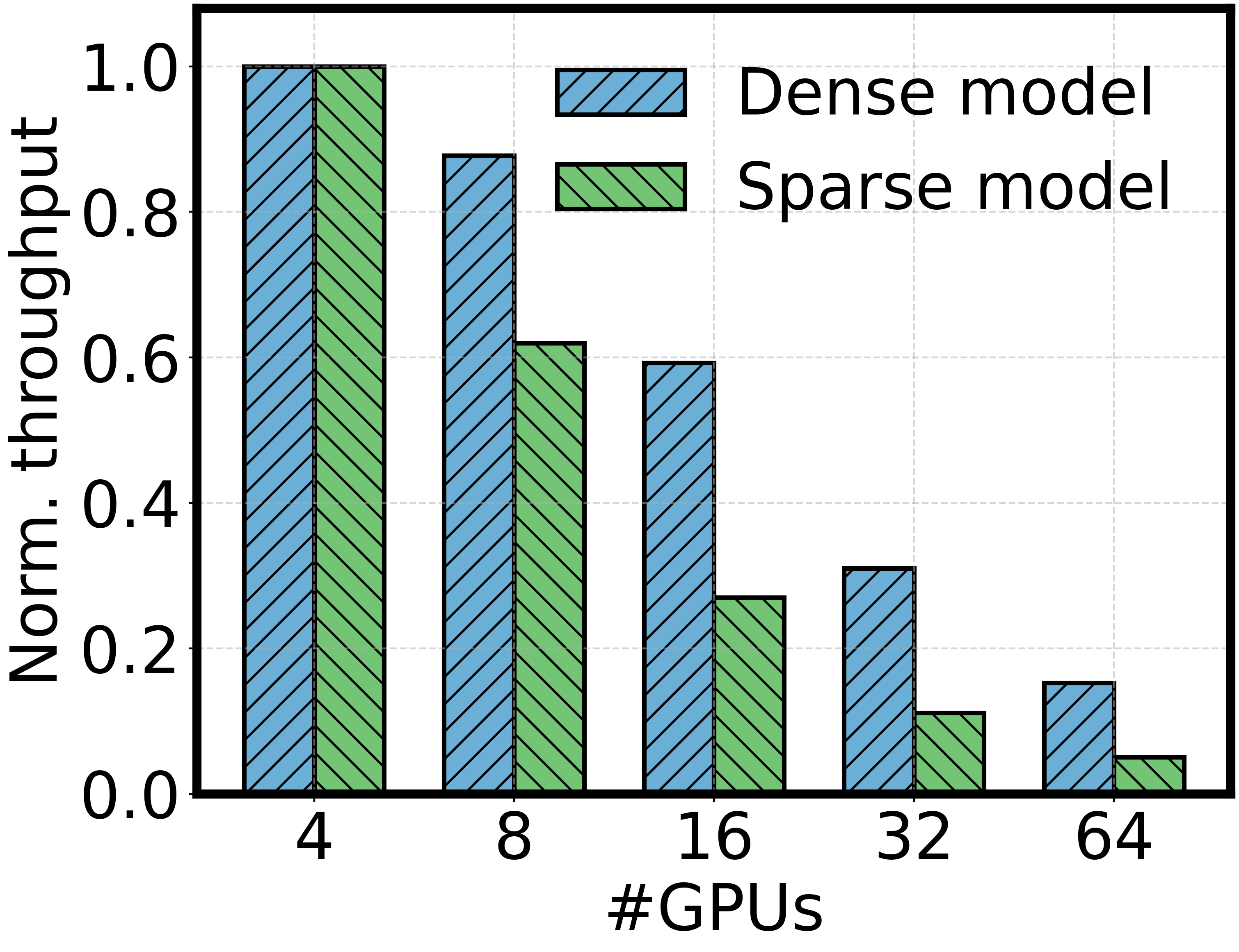}
  \end{minipage}
  }
  \subfigure[Communication over overall time.]{
  \label{fig: motivation/comm_proportion}
  \begin{minipage}{.22\textwidth}
  \centering
    \includegraphics[scale=0.2]{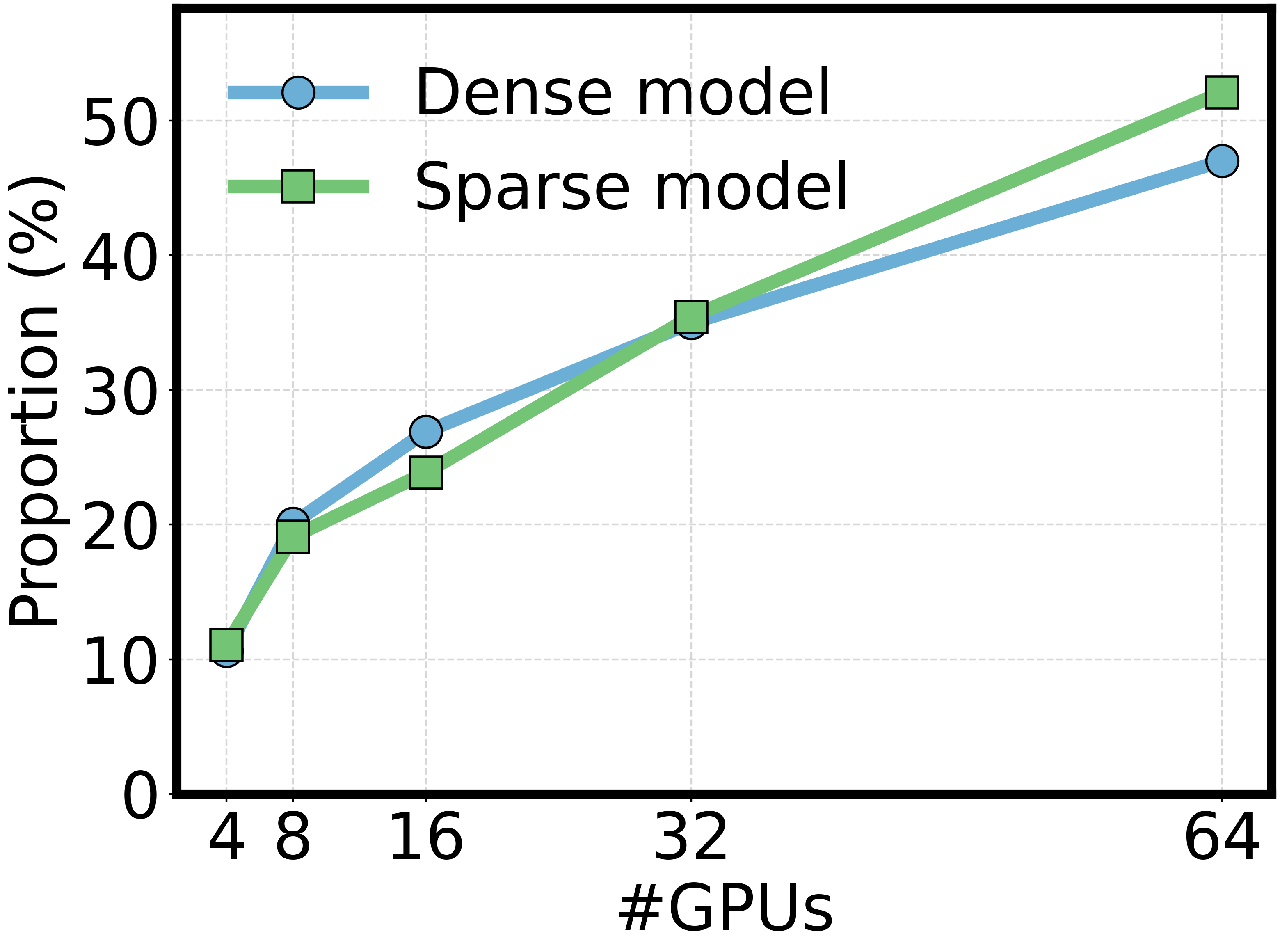}
  \end{minipage}
  }
  \vspace{-0.2cm}
  \caption{Poor scalability of training with TP.}
  \label{fig} 
\vspace{-0.5cm}
\end{figure}

Although TP shows great generality, we observe that it scales poorly with the number of GPUs in the scale-up domain. To demonstrate this, we conduct weak scaling experiments with Qwen-3~\cite{qwen3} models, where the baseline is Qwen-3 30B running on 4 GPUs and the model size increases with the number of GPUs. As shown in Figure~\ref{fig: motivation/tp_scaling}, the training throughput (batches per second) scaling degrades significantly as the system scales, especially at larger GPU counts. For example, when using 64 GPUs to train the dense model, the scaling efficiency is only \addData{15.2\%}, indicating that increasing the number of GPUs brings marginal performance gains. To further investigate the root cause, we present the scaling behavior of communication time in Figure~\ref{fig: motivation/comm_proportion}. We observe that communication time increases significantly under weak scaling, even reaching up to \addData{52.1\%} at 64 GPUs. This result suggests that the poor scalability of TP is primarily driven by the lack of communication scalability.

To further understand the scalability of TP, we briefly analyze its communication cost. Consider an MLP block in a transformer-based LLM with two \textit{Linear} layers. TP partitions the weights of the first layer row-wise and the weights of the second layer column-wise. Under this design, Megatron-LM~\cite{DBLP:conf/sc/NarayananSCLPKV21} shows that only one \texttt{All-Reduce} on the intermediate result is needed to produce the globally correct output. As a result, the TP traffic load of a typical MLP block under the widely used ring algorithm can be written as
$$T_{TP}=2sbh\frac{n-1}{n}$$
where $s$, $b$, and $h$ denote the input sequence length, batch size, and hidden size, respectively, and $n$ denotes the GPU count. 
The per-GPU traffic complexity with respect to $n$ is therefore $O(1)$ when the tensor dimensions remain fixed. Although ring-based \texttt{All-Reduce} is bandwidth optimal for this collective, the communication volume required by TP does not decrease as more GPUs participate. Moreover, the number of communication rounds increases with $n$, introducing additional startup overhead~\cite{10272398, 10.1145/3695053.3731077}. These properties limit the communication scalability of TP even when high-bandwidth interconnects are available.

\subsection{Imbalance of expert parallelism}
\label{sec: motivation/imbalance ep}
Compared with TP, EP is particularly sensitive to routing-induced load imbalance, which can degrade both communication and computation efficiency as the number of GPUs increases in a large scale-up domain.
Unlike TP, EP partitions both data and sparse weights, namely \textit{experts}, across GPUs. During execution, EP relies on two rounds of \texttt{All-to-All} communication to dispatch input activations to the target experts and then gather the corresponding outputs. From a communication perspective, this design is attractive because the theoretical communication complexity of \texttt{All-to-All} decreases as $O(\frac{1}{n})$ with the number of GPUs, suggesting that EP should in principle scale better than TP.

\begin{figure}
\centering
  \hspace{-0.3cm}
 \subfigure[Highest over average load.]{
   \label{fig: motivation/imbalance}
  \begin{minipage}{.22\textwidth}
  \centering
    \includegraphics[scale=0.2]{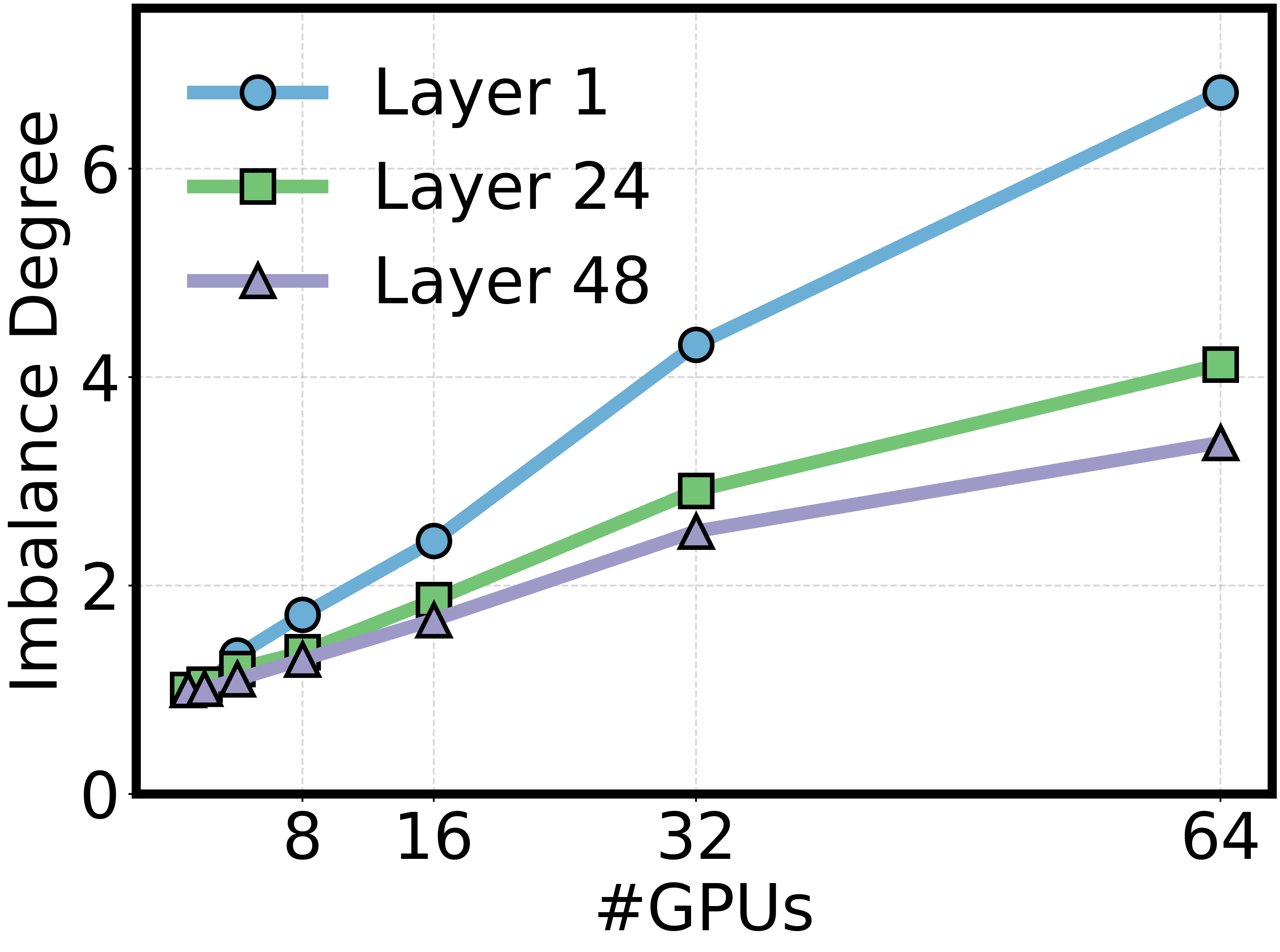}
  \end{minipage}
  }
  \subfigure[EP communication effciency scales poorly.]{
  \label{fig: motivation/epcomm}
  \begin{minipage}{.22\textwidth}
  \centering
    \includegraphics[scale=0.2]{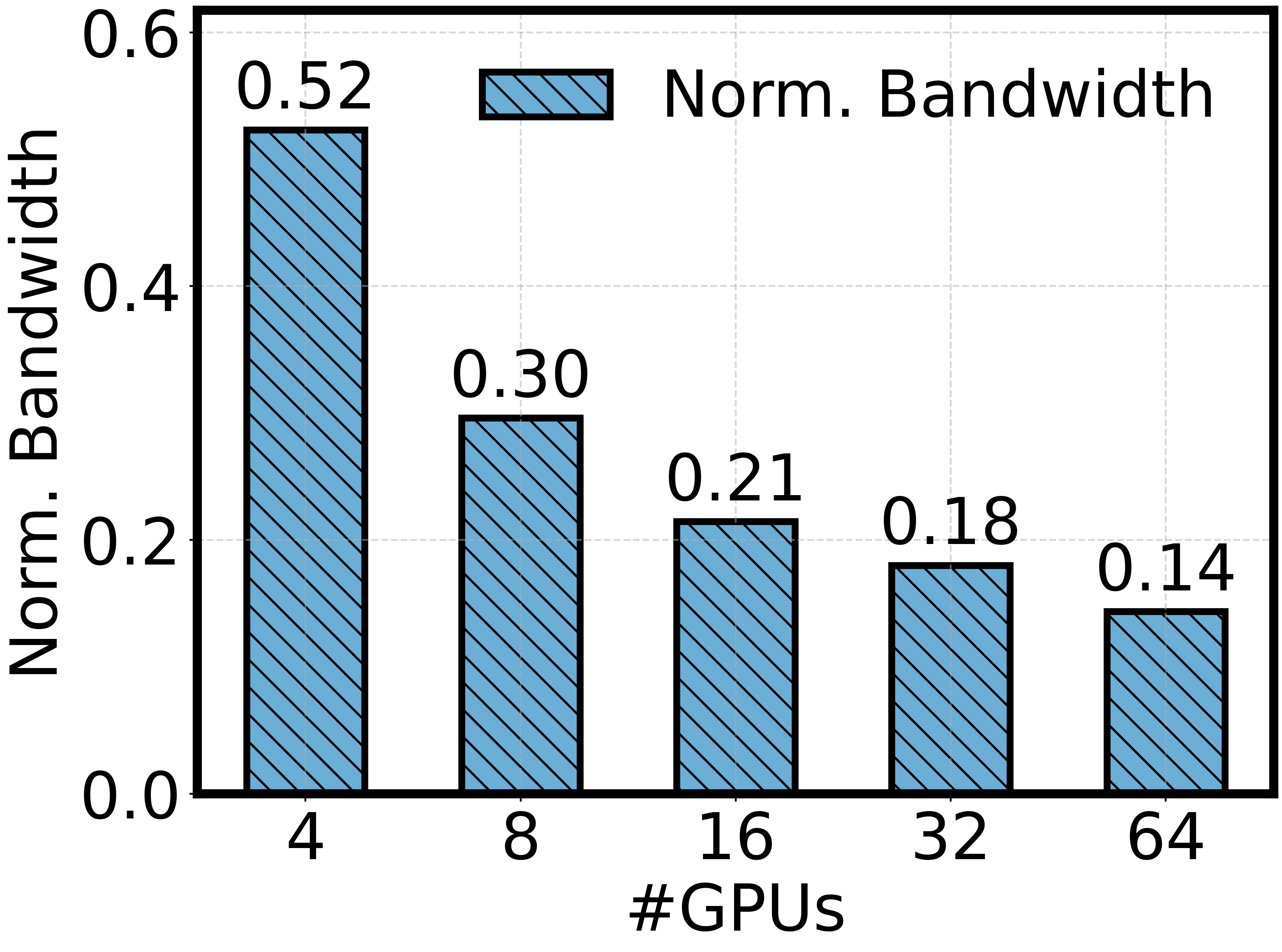}
  \end{minipage}
  }
  \vspace{-0.2cm}
  \caption{EP suffers from imbalance.}
  \label{fig: motivation/ep} 
\vspace{-0.5cm}
\end{figure}

However, in practice, the communication time of EP is dominated by load imbalance, where experts on different GPUs may receive substantially different amounts of data, leading to large variations in both communication and computation load across GPUs. Accordingly, the traffic load of EP for a given MLP layer can be written as
$$
T_{EP}=2sbhk\frac{n-1}{n}\frac{\delta(n)}{n}
$$
where $\delta(n)$ denotes the load imbalance degree, defined as the ratio between the maximum and average amount of data processed across GPUs. $k$ is the number of experts that the data needs to send to. To quantify this effect, we measure the load imbalance degree under different EP scales. As shown in Figure~\ref{fig: motivation/imbalance}, the imbalance of a 30B Qwen3 model increases sharply with the number of GPUs and reaches \addData{6.73} at 64 GPUs. This result indicates that the end-to-end communication time will be ultimately determined by the heaviest-loaded straggler, which largely explains the poor scalability observed in Figure~\ref{fig: motivation/epcomm}. Moreover, such a severe imbalance also implies substantial resource waste. For example, when training a model with 128 experts such as Qwen3 on a 64 GPU scale-up domain, an imbalance of \addData{6.73} means that some GPUs may receive almost no data, leaving valuable compute resources underutilized.

\subsection{Opportunities: two-dimensional scaling}
\label{sec: motivation/opportunity}

As these results show, both EP and TP scale poorly with the number of GPUs because their communication patterns fail to efficiently utilize the bandwidth available in a large scale-up domain. As a result, a key challenge is how to support distributed LLM training at large scale while fully exploiting the bandwidth advantage of the scale-up domain. In this paper, we argue that \textit{two-dimensional scaling of parallel strategies} provides a promising direction to address this problem. This insight is motivated by our observation of two-dimensional TP, which demonstrates that introducing an additional scaling dimension can fundamentally reshape the communication pattern and open up new opportunities for more efficient parallel execution.

\begin{figure}  
\centering
\includegraphics[width=0.9\linewidth]{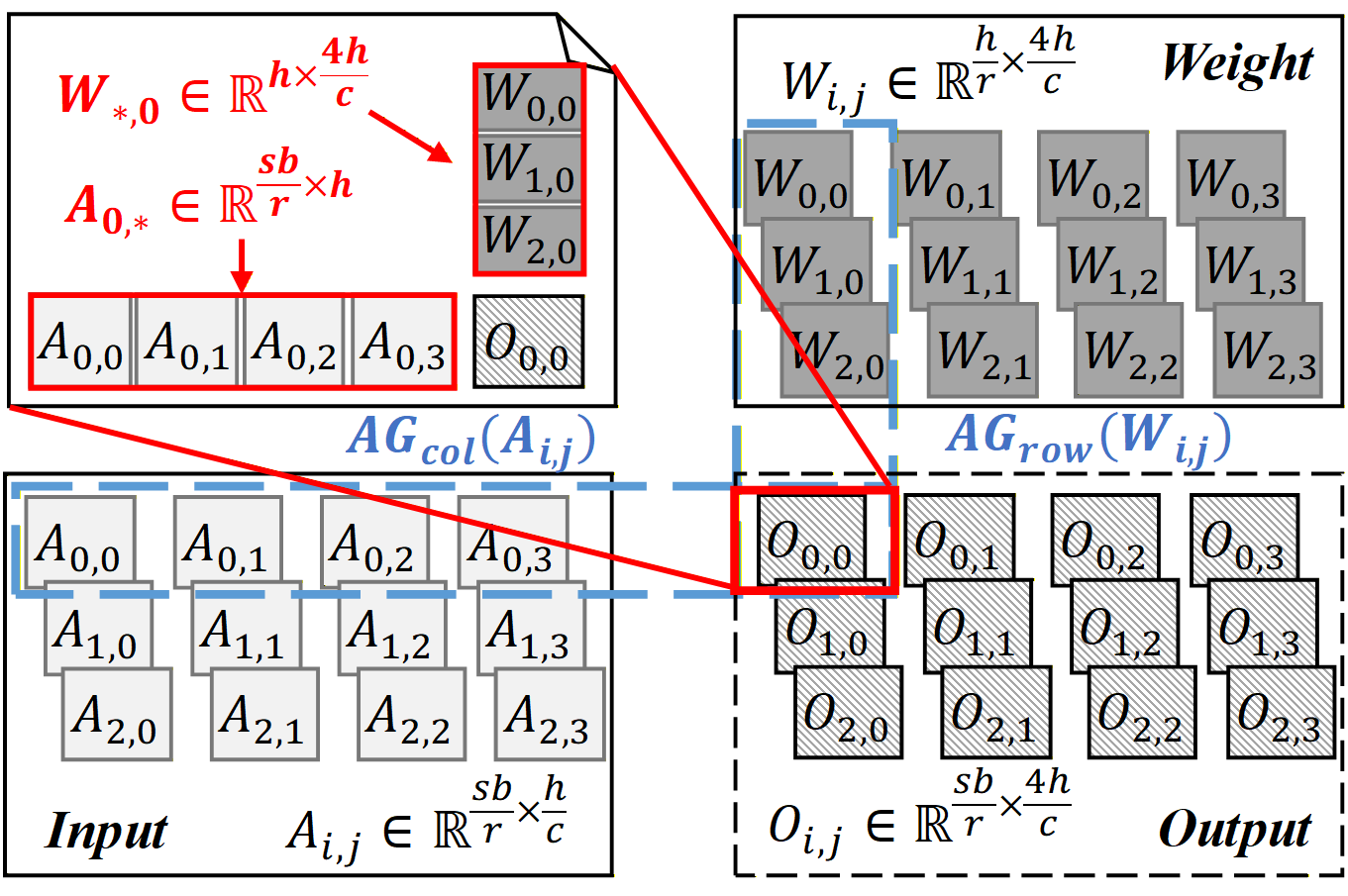}
\vspace{-0.2cm}
\caption{Collective-based 2D TP.}
\vspace{-0.4cm}
\label{fig:2DTP_illustration}
\end{figure}

\noindent \textbf{Two-dimensional TP.} As shown in Figure~\ref{fig:2DTP_illustration}, 2D TP partitions both weights and input/output activations across all GPUs. Unlike 1D TP, which partitions tensors along a single dimension, 2D TP organizes the GPUs into a logical mesh of shape $(r,c)$, where $r \times c = n$, and partitions tensors along two dimensions accordingly. For example, a weight matrix is divided into shards, or submatrices, $W_{0,0}, \ldots, W_{(r-1),(c-1)}$, where each shard $W_{i,j}$ is placed on the GPU at mesh coordinate $(i,j)$. Prior work~\cite{10177476, 10.1145/3620666.3651357} uses classical distributed matrix multiplication algorithms such as Cannon~\cite{10.5555/905686} and SUMMA~\cite{10.5555/899248} to ensure correctness in 2D TP. More recent studies favor collective-based matrix multiplication~\cite{10.1145/3695053.3731077, DBLP:journals/corr/abs-2105-04663}, which avoids the frequent transfer startup overhead of those designs. As shown in Figure~\ref{fig:2DTP_illustration}, in a typical linear layer, each GPU $(i,j)$ first gathers the required weight and activation shards into $W_{i,*}$ and $A_{*,j}$ through per-column and per-row \texttt{All-Gather}, respectively, and then performs the local GEMM to produce the globally correct output shard $O_{i,j}$.

\noindent \textbf{Advantages of 2D TP.}
Although 2D TP does not reduce the computation workload per GPU, it can substantially reduce communication cost by changing the data partitioning and communication pattern of distributed matrix multiplication. Unlike 1D TP, which requires an \texttt{All-Reduce} across the full device set, 2D TP employs per-row and per-column \texttt{All-Gather} operations to collect the required activation and weight shards. Since tensors are partitioned across all $n$ GPUs while each collective involves only $r$ or $c$ GPUs, the communication volume per GPU can decrease as the mesh expands. For a square mesh with $r=c=\sqrt{n}$, the per-GPU traffic complexity becomes $O(\frac{1}{\sqrt{n}})$, compared with $O(1)$ for 1D TP under fixed tensor dimensions. This advantage comes from restructuring the distributed computation rather than improving the efficiency of the \texttt{All-Reduce} collective itself, making 2D TP increasingly attractive for large scale-up domains.

\noindent \textbf{Limited usage of 2D TP in traditional DCNs.} Despite its better communication scalability than 1D TP, 2D TP has seen limited adoption in practice. While some systems exploit 2D TP on specialized GPU topologies such as 2D torus networks~\cite{10.1145/3695053.3731077, 10.1145/3620666.3651357}, many widely used training frameworks either do not support it~\cite{DBLP:conf/sc/NarayananSCLPKV21, 10.1145/3394486.3406703} or do not treat it as a standard functionality for LLM training. A main reason is that the scale-up domain of traditional GPU systems is often too small for 2D TP to deliver clear benefits. Consider a typical transformer MLP block with two linear layers, where $W^{L_1}\in \mathbb{R}^{h\times 4h}$, $W^{L_2}\in \mathbb{R}^{4h\times h}$, and the input activation $A^{L_1}\in \mathbb{R}^{s\times b\times h}$ are distributed over a $(\sqrt{n},\sqrt{n})$ GPU mesh. For the first linear layer, the communication consists of a column-wise weight \texttt{All-Gather} with traffic load $4h^2\frac{\sqrt{n}-1}{n}$ and a row-wise activation \texttt{All-Gather} with traffic load $sbh\frac{\sqrt{n}-1}{n}$. For the second linear layer, the communication follows the same pattern, except that the input activation becomes $A^{L_2}\in \mathbb{R}^{s\times b\times 4h}$ as it is the output of the first layer. The total traffic load of 2D TP is therefore
$$
T_{2DTP}=(5sbh+8h^2)\frac{\sqrt{n}-1}{n}
$$
Although its complexity with respect to GPU count is $O(\frac{1}{\sqrt{n}})$, the constant terms remain large. In particular, the activation term $5sbh$ is much larger than the corresponding $2sbh$ term in 1D TP, which can lead to higher communication cost in practice. Since the scale-up domain in traditional DCNs is often limited to 8 GPUs, such a small scale is usually insufficient to offset this disadvantage.

\begin{figure}  
\centering
\includegraphics[width=0.9\linewidth]{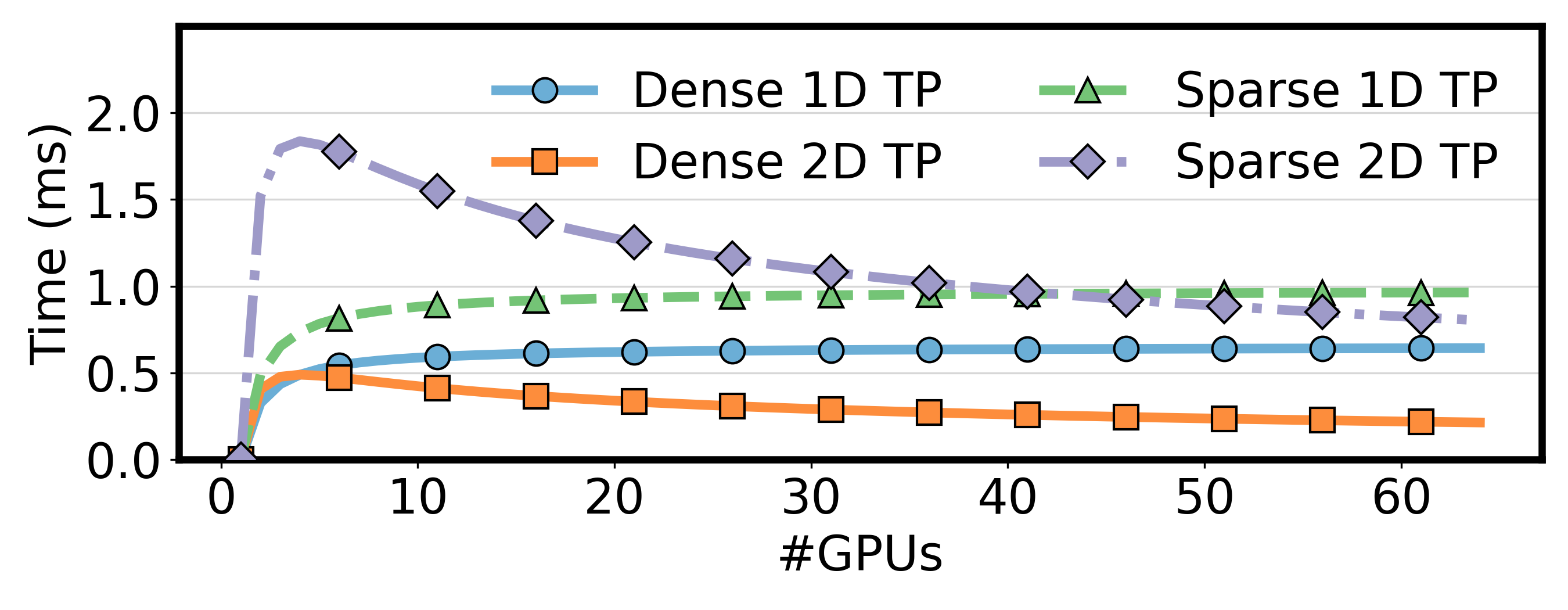}
\vspace{-0.3cm}
\caption{Ideal communication for an MLP, with a hidden size = 2048, immediate size = 768.}
\vspace{-0.4cm}
\label{fig:ideal_communication_scalings}
\end{figure}

\noindent \textbf{2D scaling parallelism and its challenges.} The above analysis leads to two key insights for improving training efficiency in the scale-up domain. First, a large scale-up domain \textit{changes the tradeoff} between 1D parallelism and 2D parallelism, making 2D TP much more practical. As discussed above, 2D TP can be less favorable than 1D TP at small scales because of its larger constant communication cost. However, as the number of GPUs increases, the asymptotic advantage of 2D TP, namely $O(\frac{1}{\sqrt{n}})$ versus $O(1)$, becomes increasingly pronounced. This not only offsets its constant disadvantage, but can also reduce the overall communication cost, as shown in Figure~\ref{fig:ideal_communication_scalings}. Second, the core idea of 2D scaling, namely restricting communication to GPU rows or columns, can substantially reduce traffic load and can therefore be applied beyond TP to improve existing parallel strategies and their combinations in the scale-up domain. These observations suggest that 2D scaling provides a promising foundation for improving training efficiency at large GPU counts. However, fully exploiting this opportunity in the scale-up domain still faces the following challenges:
\begin{itemize}[leftmargin=0.4cm, itemsep=1pt]
\item \textbf{Limited extensions to emerging LLM architectures.} Existing 2D scaling strategies such as 2D TP are primarily designed for dense LLMs. In contrast, how to extend 2D scaling to EP, which is central to sparse LLMs, remains largely unexplored. Moreover, as the scale-up domain continues to grow, existing parallel strategies may also require higher-dimensional extensions to effectively reduce transmission cost.
\item \textbf{Suboptimal parallel configurations.} Even with multiple two-dimensional scaling strategies, achieving the best training performance remains difficult because the design space is jointly determined by dataflow, logical GPU topology, and communication granularity. These factors are tightly coupled, and suboptimal choices can easily offset the potential gains of 2D scaling.
\item \textbf{Blocked system execution.} Current LLM training pipelines rely on overlapping communication with compute streams to sustain high throughput. However, the unscheduled or imbalanced transmissions introduced by new parallel strategies can still block the execution pipeline, reducing effective overlap and ultimately degrading end-to-end training throughput.
\end{itemize}  
\section{System design}

\subsection{System overview}
\label{sec: system overview}

\begin{figure}
	\includegraphics[scale=0.55]{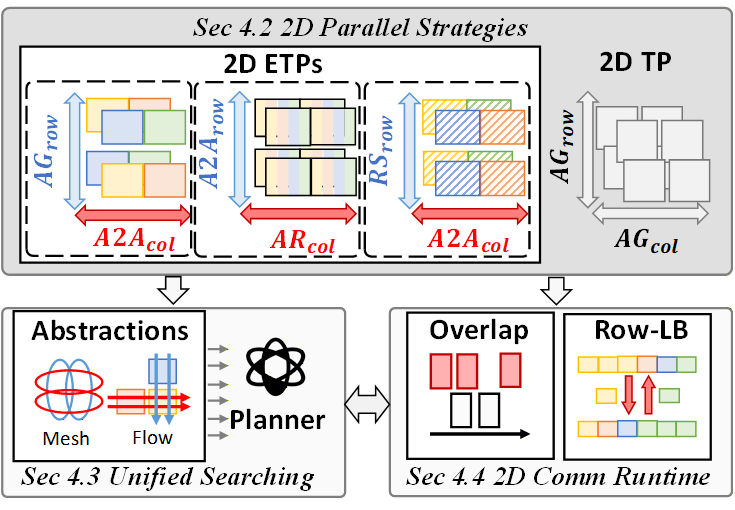}
	\centering
	\vspace{-0.3cm}
	\caption{\system overview.}
	\label{fig: system_overview}
	\vspace{-0.4cm}
\end{figure}

The goal of \system is to make two-dimensional scaling practical and efficient for large-scale LLM training in the scale-up domain. As shown in \cref{sec: motivation}, neither TP nor EP scales well when the GPU count becomes large, as TP is fundamentally limited by poor communication scalability, while EP suffers from severe load imbalance. Although 2D scaling provides a promising direction, fully exploiting it requires addressing three coupled challenges: extending 2D parallelism beyond dense models to sparse MoE training, searching a much richer parallel configuration space, and preventing runtime communication bottlenecks from degrading end-to-end throughput. To address these challenges, \system follows a unified design centered on communication-efficient 2D execution.

Figure~\ref{fig: system_overview} illustrates the workflow of \system. Given a model and a target scale-up domain, \system first constructs a communication-efficient 2D execution space by introducing new 2D parallel alternatives, including 2D ETP for MoE layers and 2D TP for other layers. It then represents these alternatives using a unified abstraction based on \textit{MeshLayout}, \textit{Dataflow}, and \textit{ParallelGroup}, and applies a communication-driven search policy to reduce the enlarged 2D space into a planner-compatible subspace. An existing planners~\cite{DBLP:conf/sc/NarayananSCLPKV21, 10.1145/3394486.3406703}, such as Alpa~\cite{DBLP:conf/osdi/ZhengLZZCHWXZXG22}, is then used to determine the remaining global decisions and generate the static parallelization plan. Finally, \system applies runtime communication optimization, including dependency-decoupled overlap and cross-row MoE rebalancing, to preserve throughput under dynamic communication variation during execution. Together, these components allow \system to connect new 2D parallel mechanisms, practical configuration search, and efficient runtime execution within a single training framework.

\subsection{Two-dimensional parallelism for MoE}
\label{sec: 2D ETP Design}
Newly MoE-based LLM training usually employs expert parallelism to both reduce the transmission load and memory footprints. Although previous work has shown that EP can be more efficient than TP in scale-up domain~\cite{DBLP:conf/sigcomm/ShouLNM0JLXLCY025}, EP can lead to severe load imbalance and even offset its advantages as the expansion of scale-up domain (\cref{sec: motivation}). Thus, a critical challenge is how to keep the advantages of EP but make it scale more balanced. Following the 2D scaling, we propose 2D ETP, which is the 2D parallelism specific to MoE models.

\begin{figure*}
	\includegraphics[scale=0.45]{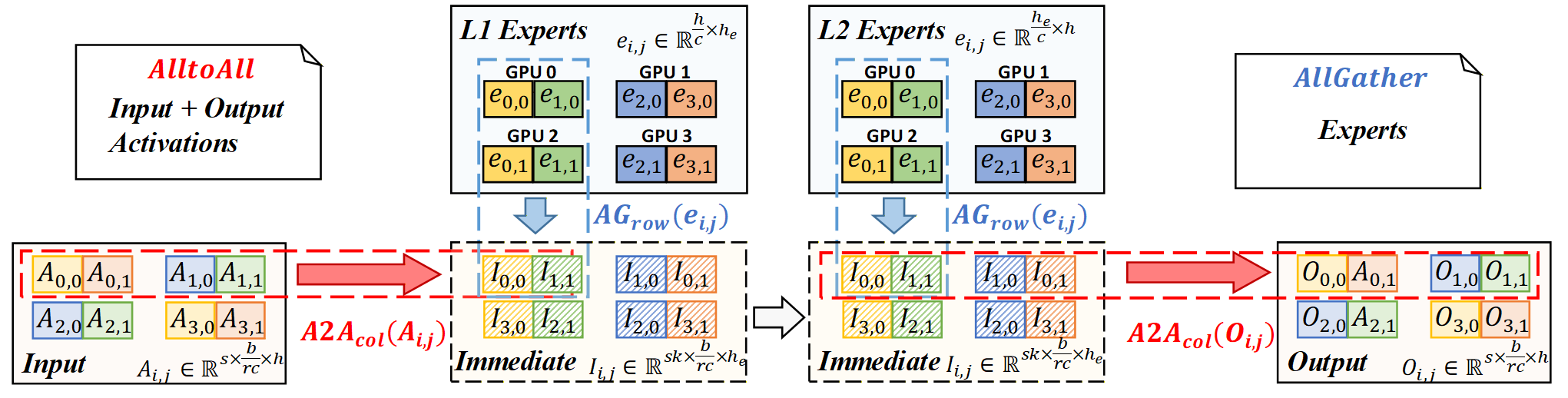}
	\centering
	\vspace{-0.3cm}
	\caption{An example of 2D ETP (Immediate activation stationary form) with a ($2\times 2$ GPU mesh. The experts, i.e., weights, are both distributed and partitioned. The activations are only partitioned in the batch size dimension (other dimensions can be found in Figure \ref{fig: data flow}).}
	\label{fig: IAS_ETP}
	\vspace{-0.5cm}
\end{figure*}

\noindent \textbf{Two-dimensional ETP.}
The key idea of two-dimensional scaling is to restrict communication to GPU rows or columns rather than the full device set. Following this principle, ScaleWeave introduces two-dimensional expert tensor parallelism (2D ETP) for MoE layers. Consider an $(r,c)$ GPU mesh with $n=rc$, where GPU $(i,j)$ denotes the device at row $i$ and column $j$. Experts are distributed across the $r$ rows, while each expert is further partitioned across the $c$ GPUs within its assigned row. Given $M$ experts, each row stores $M/r$ experts, and GPU $(i,j)$ holds the $j$-th shard of these experts. Unlike 2D TP, the basic 2D ETP design partitions input activations only along the batch dimension, distributing them across all $n$ GPUs.

Under this layout, 2D ETP proceeds in four steps, as shown in Figure~\ref{fig: IAS_ETP}. First, GPUs perform a per-column \texttt{All-to-All} to dispatch input activations to the rows containing their target experts. Second, a per-row \texttt{All-Gather} collects the required expert weight shards for local computation. Third, each GPU computes the outputs of its assigned experts using the received activations and gathered weights. Finally, another per-column \texttt{All-to-All} returns the expert outputs to their original token owners. Consequently, token dispatch and output collection are confined to GPU columns, while expert weight communication is restricted to GPU rows.
For a given MLP layer, the traffic load of 2D ETP is
$$
T_{2DETP}^{MLP}=2sbhk\frac{\delta(\sqrt{n})}{n}\frac{\sqrt{n}-1}{\sqrt{n}}+2Mhh_e\frac{\sqrt{n}-1}{n},
$$
where $k$ denotes the number of activated experts per token, and $\delta(\sqrt{n})$ characterizes the load imbalance within a group of $\sqrt{n}$ GPUs. The first term captures the two per-column \texttt{All-to-All} operations on activations, while the second term represents the per-row \texttt{All-Gather} operations on expert weights. Unlike conventional EP, which performs token exchanges across the full device set, 2D ETP restricts expert dispatch to smaller GPU groups. This reduces the number of communication participants and can alleviate routing-induced imbalance when the resulting token distribution is more balanced. Consequently, 2D ETP provides additional opportunities to improve communication efficiency in large scale-up domains. This is the basic Immediate-activation-stationary (IAS) form of our 2D ETPs, we left the details of our ES and NAS forms of 2D ETP in the supplementary materials.

\noindent \textbf{Cooperation with 2D TP.}
While 2D ETP is well-suited for MoE MLP layers, it potentially introduces a layout mismatch with 2D TP in attention layers. As discussed in \cref{sec: motivation}, 2D TP partitions activations along both the batch dimension $b$ and the hidden dimension $h$, whereas 2D ETP expects activations to be partitioned only along $b$. To make 2D ETP cooperate with 2D TP, \system inserts a lightweight layout transformation between the two layers. Concretely, the output activation on GPU $(i,j)$ from the attention output projection is $A_{i,j}^{Attn}\in\mathbb{R}^{s\times \frac{b}{r}\times \frac{h}{c}}$. A per-column \texttt{All-to-All} then reorganizes these activations so that each GPU gathers all hidden-dimension slices for $\frac{b}{rc}$ of its local batches. After the transformation, each GPU holds complete activations for $\frac{b}{n}$ batches, which matches the input layout required by 2D ETP. The traffic load of this transformation is
$$
T_{2DETP}^{Transform}=sbh\frac{\sqrt{n}-1}{n}.
$$
This design allows 2D TP and 2D ETP to operate as compatible building blocks within the same transformer stack. In practice, the layout transformation is implemented as an asynchronous GPU collective. Our profiling shows that its communication kernels execute without substantial additional synchronization overhead. Moreover, the transformation involves only a subset of GPUs within each communication group, limiting its data transfer cost in large scale-up domains.

\noindent \textbf{Memory footprints.}
Compared with traditional 1D TP and 1D EP, our 2D designs partition both activations and weights across GPUs, reducing the static memory footprint per GPU. For 2D ETP, the per-GPU memory footprint scales as $(M_{data}+M_{model})/n$, the same as 1D EP and 1D ETP. The main additional cost comes from the communication buffer used by the layout transformation between 2D TP and 2D ETP. However, this buffer can be reused across transformer blocks, so the extra dynamic memory overhead remains small relative to the overall model footprint.

\begin{figure*}
\centering
  \subfigure[Non-MoE activation stationary (NAS) 2D ETP.]{
  \label{fig: NA_ETP}
  \begin{minipage}{.95\textwidth}
    \includegraphics[scale=0.45]{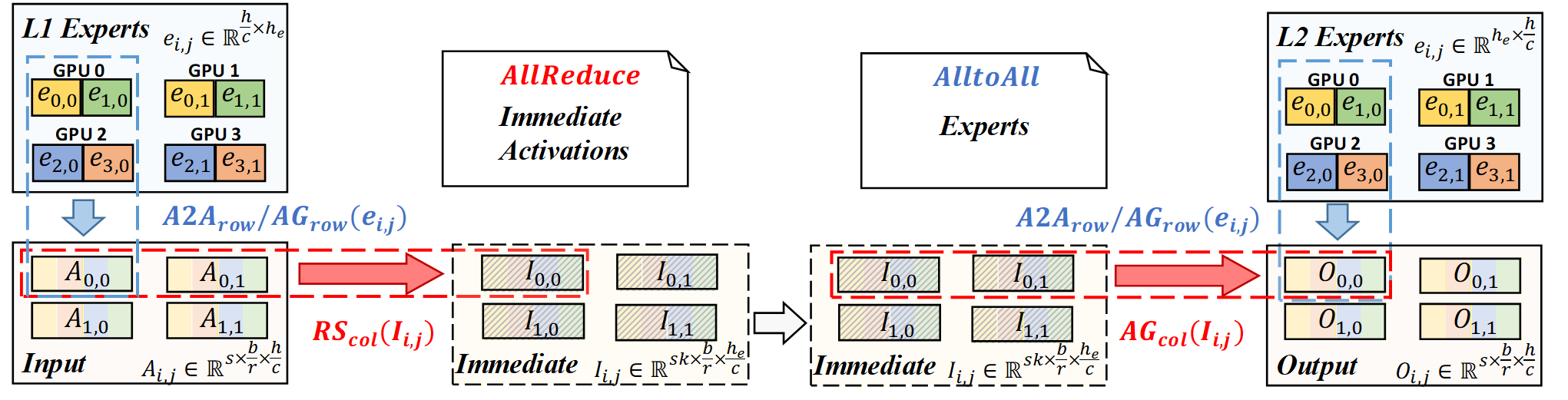}
  \end{minipage}
  }
  \subfigure[Expert stationary (ES) 2D ETP]{
  \label{fig: ES_ETP}
  \begin{minipage}{.95\textwidth}
  \hspace{0.05cm}
    \includegraphics[scale=0.45]{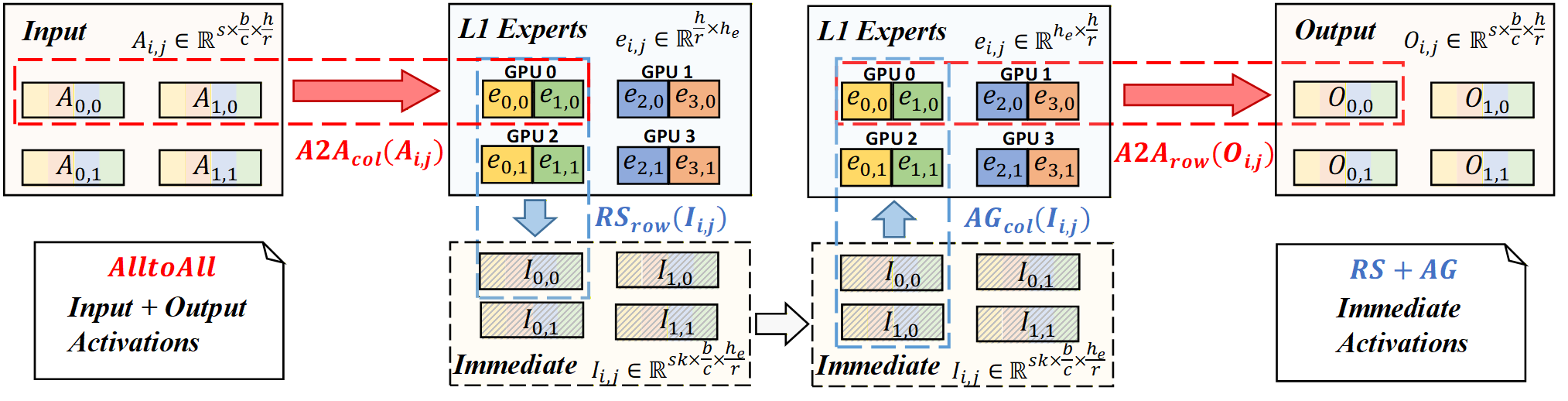}
  \end{minipage}
  }
  \vspace{-0.3cm}
   \caption{Different dataflows of 2D ETP. (a) NAS 2D ETP only transfers the immediate activations and experts. (b) ES 2D ETP only transfers the input, output and immediate activations, while keeping the expert stationary.}
  \label{fig: data flow} 
  \vspace{-0.4cm}
\end{figure*}

\subsection{Unified Parallelism Abstraction and Policy} 
\label{sec: Unified Parallelism Abstraction}
The introduction of two-dimensional parallelism substantially enlarges the parallel configuration space. Beyond conventional one-dimensional parallelism, \system must jointly capture several tightly coupled dimensions, including the logical mesh layout, the dataflow of distributed computation, and the composition of nested parallel strategies. Existing automatic parallelization frameworks~\cite{DBLP:conf/osdi/ZhengLZZCHWXZXG22, DBLP:conf/osdi/UngerJ0LBNRPMML22, DBLP:conf/sosp/JiaPTWZA19, DBLP:conf/asplos/SongYJJKKL23} are largely built around one-dimensional abstractions, and therefore cannot naturally express or search the richer design space introduced by 2D TP and our 2D ETP. To address this limitation, we propose a unified abstraction for 2D parallelism that factorizes the configuration space into a small set of orthogonal and composable primitives. This abstraction serves to capture the key performance-determining factors of 2D execution, and it exposes them in a structured form that can be readily incorporated into existing parallel search frameworks.

\subsubsection{Unified abstraction}
\ 

\noindent We represent a 2D parallel configuration using three primitives:
\begin{itemize}[leftmargin=0.4cm, itemsep=1pt]
    \item \textbf{MeshLayout}\ $\mathcal{L}(\mathcal{O}, r, c, s_d, s_w)$. Given a set of operators $\mathcal{O}$ and a device set, \textbf{MeshLayout} specifies how the associated activations and weights are partitioned and mapped onto a two-dimensional $(r \times c)$ device mesh.

    \item \textbf{Dataflow}\ $\mathcal{D}(\mathcal{O}, f)$. Given operators $\mathcal{O}$, \textbf{Dataflow} specifies how distributed computation is executed by determining which tensors remain stationary and which are communicated across the mesh, where $f$ denotes the dataflow mode.

    \item \textbf{ParallelGroup}\ $\mathcal{G}(\mathcal{O}, \mathcal{L}, \mathcal{D})$. \textbf{ParallelGroup} captures the composition of parallel strategies by organizing operators into hierarchical groups, where each group is associated with a specific layout $\mathcal{L}$ and dataflow $\mathcal{D}$.
\end{itemize}
These primitives provide a unified representation for 2D parallel configurations, including 2D TP, 2D ETP, and their nested combinations, while preserving a structured form that existing search frameworks can readily consume.

\noindent \textbf{Mesh layout.} 
2D parallelism introduces a new degree of freedom in the logical GPU topology. Given a GPU mesh of size $(r\times c)$, communication can be decomposed into per-row and per-column transfers. The communication volume along each dimension depends on the tensor layout and selected dataflow. Consequently, the mesh shape determines how communication traffic is distributed across the two dimensions. As a result, the mesh shape directly determines the communication balance across the two dimensions. For example, for an MLP layer, the per-column traffic of 2D TP and 2D ETP can be written as $8h^2\frac{(c-1)}{n}$ and $2Mhh_e\frac{(c-1)}{n}$, respectively. To make this layout explicit, we use $s_d$ and $s_w$ to denote the slicing dimensions of activations and weights. For example, $s_d=(0,rc,0)$ and $s_w=(r,c,0)$ indicate that the activation $A\in \mathbb{R}^{s\times b\times h}$ is partitioned only along the batch dimension, while the weight $W\in \mathbb{R}^{M\times h\times h_e}$ is partitioned along both the number of experts and the hidden dimension. In this way, $\mathcal{L}(\mathcal{O}, r, c, s_d, s_w)$ jointly specifies the device layout and the tensor layout.

\noindent \textbf{Dataflow.} 
Beyond layout, 2D parallelism also admits multiple execution patterns depending on which tensors remain stationary. For 2D TP, classical dataflows include LS, RS, and OS~\cite{10.1145/3695053.3731077}, which can be implemented with different combinations of collective communication. Our 2D ETP further extends this design space with three additional dataflow patterns, illustrated in Figure~\ref{fig: data flow}. The immediate-activation-stationary (IAS) pattern is the basic pattern we present before, where intermediate activations remain local. In the non-MoE-activation-stationary (NAS) pattern, activations are repartitioned across columns to match expert placement, and partial experts are collected through \texttt{All-to-All} or \texttt{All-Gather} before computation, followed by per-column \texttt{All-Reduce} to aggregate immediate activations. In the expert-stationary (ES) pattern, expert parameters remain local, and both immediate and non-MoE activations are exchanged across GPUs.

These dataflows expose different communication-computation tradeoffs.
For example, ES avoids transmitting expert parameters and is therefore favorable when expert weights dominate the traffic, while IAS reduces activation movement and is more effective when activation traffic is the bottleneck. By abstracting them as $\mathcal{D}(\mathcal{O}, f)$, \system unifies TP dataflows (LS, RS, OS) and ETP dataflows (IAS, NAS, ES) under the same interface, allowing existing search frameworks to reason about them as one configuration dimension rather than as separate hand-designed strategies.

\noindent \textbf{Parallel composition.} 
Modern training workloads often combine multiple forms of parallelism, resulting in hierarchical execution structures. For example, a system may use outer 1D EP while applying inner 2D TP within each expert group. The challenge is that the communication and data placement of one level depend on the configuration of another. When the inner parallelism changes from 2D TP to 2D ETP, the placement of experts and activations changes accordingly, and the outer level must adapt its communication schedule. To capture this dependency, $\mathcal{G}(\mathcal{O}, \mathcal{L}, \mathcal{D})$ treats a parallel region as a composable unit associated with a specific layout and dataflow. This allows nested parallel strategies to be represented in the same abstraction, instead of requiring a separate search space for each combination.

\subsubsection{Communication-driven search policy}

\SetAlgoSkip{SkipBeforeAndAfter}
\begin{algorithm}[t]
\caption{\system communication-driven search with configuration reduction.}
\label{alg:comm-search}
\KwInput{$G$, model graph; $\mathcal{C}_L, \mathcal{C}_D, \mathcal{C}_G$}
\KwOutput{$P^{final}$}

\SetInd{0.5em}{0.5em}
$\hat{\mathcal{C}} \leftarrow \varnothing$\;

\BlankLine
\algorithmiccomment{/* Partition the model into groups that share 2D configurations */}\\
$\mathcal{G} \leftarrow \textsc{ExtractGroups}(G)$\;

\BlankLine
\algorithmiccomment{/* Enumerate primitive tuples and evaluate communication cost */}\\
\For{$\KwAll g \in \mathcal{G}$}{
    \For{$\KwAll \mathcal{L} \in \mathcal{C}_L$}{
        \For{$\KwAll \mathcal{D} \in \mathcal{C}_D$}{
            
            $T_{comm} \leftarrow \textsc{CommCost}(g, \mathcal{L}, \mathcal{D})$\;
            
            \For{$\KwAll \mathcal{G}' \in \mathcal{C}_G$}{
                
                $T_{reshard} \leftarrow \textsc{ReshardCost}(g, \mathcal{G}', \mathcal{L}, \mathcal{D})$\;
                
                $T \leftarrow T_{comm} + T_{reshard}$\;
                
                \algorithmiccomment{/* Retain only promising primitive tuples */}\\
                \If{$T$ is among Top-$k$ for $g$}{
                    $\hat{\mathcal{C}}.add((g,\mathcal{L}, \mathcal{D}, \mathcal{G}'))$\;
                }
            }
        }
    }
}

$G_{red} \leftarrow \textsc{ApplyPrimitiveConstraints}(G, \hat{\mathcal{C}})$\;

\BlankLine
\algorithmiccomment{/* Use an existing planner like Alpa */}\\
$P_{global} \leftarrow \textsc{ExistingPlanner}(G_{red})$\;

$P^{final} \leftarrow \textsc{Assemble}(P_{global}, \hat{\mathcal{C}})$\;

\Return{$P^{final}$}\;
\end{algorithm}

\noindent \textbf{Communication-driven search policy.}
With the unified abstraction, \system can represent diverse 2D parallel configurations, including 2D TP, 2D ETP, and their nested combinations, within a single search space. This unified space exposes richer optimization opportunities, but it also significantly increases the search complexity. To make such a space compatible with existing parallelism search frameworks, \system introduces a reduction policy that shrinks the 2D search space before invoking an existing planner. The key idea is that, under a fixed operator partitioning, different 2D configurations primarily differ in their communication cost rather than their computation workload. \system therefore focuses on 2D-specific communication decisions, including per-row and per-column collectives as well as cross-group layout transformations, and retains a small set of low-cost primitive combinations as a reduced candidate space for the downstream planner.

\noindent \textbf{Search algorithm.}
Algorithm~\ref{alg:comm-search} shows the search procedure. We first call \textsc{ExtractGroups} to partition the model graph $G$ into operator groups that share the same 2D configuration. Each group serves as the basic search unit on which MeshLayout, Dataflow, and ParallelGroup are instantiated. For each group $g$, the algorithm enumerates candidate $\mathcal{L} \in \mathcal{C}_L$ and $\mathcal{D} \in \mathcal{C}_D$, and applies $(g,\mathcal{L},\mathcal{D})$ to evaluate the induced communication cost, including per-row and per-column traffic and the synchronization overhead of the selected collective pattern. It then enumerates candidate ParallelGroup $\mathcal{G}' \in \mathcal{C}_G$ and uses \textsc{ReshardCost}$(g,\mathcal{G}',\mathcal{L},\mathcal{D})$ to estimate the extra cost caused by layout and dataflow transformations across nested groups. The total score of a primitive tuple is
$$
T(g,\mathcal{L},\mathcal{D},\mathcal{G}')=
T_{\text{comm}}(g,\mathcal{L},\mathcal{D})+
T_{\text{reshard}}(g,\mathcal{G}',\mathcal{L},\mathcal{D}).
$$
We retain only the Top-$k$ tuples with the lowest communication cost and insert them into the reduced candidate set $\hat{\mathcal{C}}$. After this primitive search, \textsc{ApplyPrimitiveConstraints} materializes $\hat{\mathcal{C}}$ as explicit constraints on the original graph, converting the enlarged 2D space into a planner-compatible reduced subspace. We then invoke a \textsc{Planner}, such as Alpa~\cite{DBLP:conf/osdi/ZhengLZZCHWXZXG22}, on the constrained graph $G_{red}$ to determine the remaining global decisions, including operator placement and other non-2D parallel choices. Finally, \textsc{Assemble} merges the planner output with the retained primitive tuples in $\hat{\mathcal{C}}$ and returns the final parallelization plan.

\begin{figure}
	\includegraphics[scale=0.34]{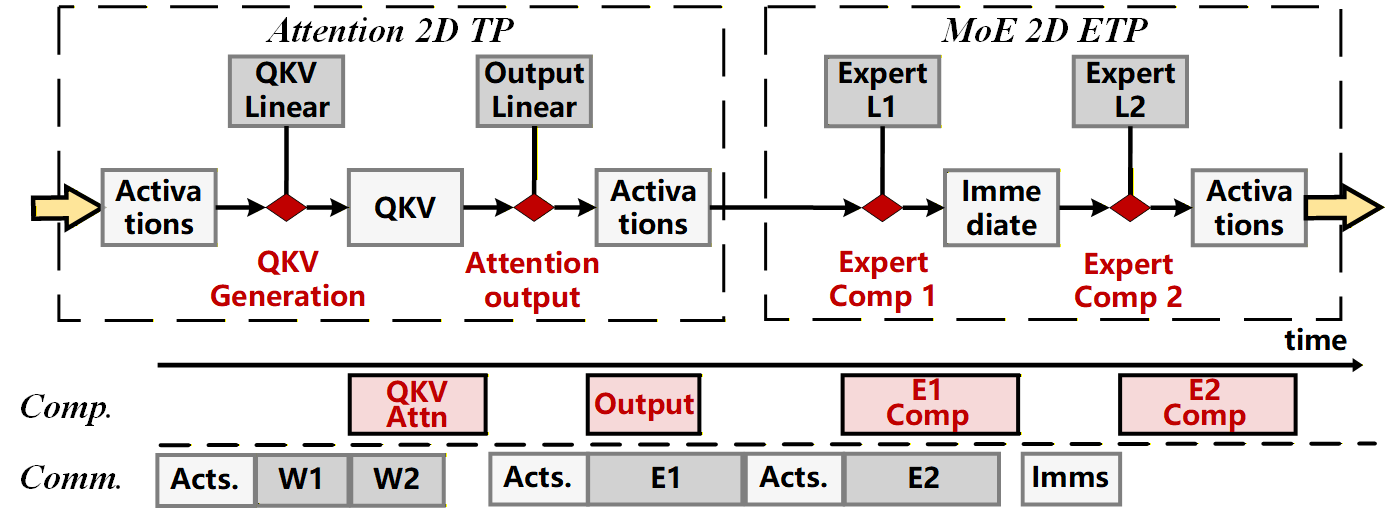}
	\centering
	\vspace{-0.3cm}
	\caption{Overlap the weight transmission between consecutive 2D parallel compuataions.}
	\label{fig: overlapping}
	\vspace{-0.4cm}
\end{figure}

\noindent \textbf{Discussion.}
We claim that the core innovation of our design is not a new end-to-end planner, but a unified 2D representation together with a reduction strategy that makes existing planners compatible with 2D parallelism. Its benefit comes from exposing 2D-specific execution choices, as explicit primitives, and then filtering them through communication-aware scoring before global planning. As a result, \system extends the searchable space to cover 2D TP, 2D ETP, and their nested combinations with 1D parallelism, while keeping the overall search practical and preserving compatibility with existing optimization frameworks.

\subsection{Runtime Communication Optimization}
\label{sec: Runtime Communication Optimization}

With 2D parallelism and the corresponding search policy, \system can derive efficient parallel configurations for training and inference in the scale-up domain. In practice, however, the achieved performance still depends heavily on runtime communication behavior. Even under a good static configuration, training throughput can be limited by blocked execution when communication is insufficiently overlapped with computation, or when MoE routing creates severe load imbalance across GPUs. To address this issue, \system introduces a dependency-decoupled overlapping schedule that improves communication and computation overlap, and a cross-row MoE rebalancing mechanism that mitigates routing-induced stragglers.

\noindent \textbf{Dependency-decoupled overlapping schedule.}
In realistic deployment, the performance of these parallel strategies can be largely impacted by the communication-computation overlap, where poor overlap can easily lead to blocked execution. However, since the communication time can vary due to the imbalance of MoE routing~\cite{DBLP:conf/ppopp/FasterMoE, DBLP:conf/sigcomm/LiuWJ23} and variable-length training~\cite{DBLP:conf/eurosys/JiangJ00024, DBLP:conf/sosp/0002CT00025}, it is difficult to calculate a static and deterministic overlapping pipeline.
Our overlapping schedule is motivated by a simple observation that for consecutive 2D operators, the critical dependency is typically carried by activations, while weight communication is often independent of the preceding computation. As shown in Figure~\ref{fig: overlapping}, for both OS 2D TP and NAS 2D ETP over two consecutive linear layers, activation delivery remains on the critical path, whereas the communication of the next layer weights can be issued earlier. \system therefore overlaps the weight communication of the second layer with the computation of the first layer, while explicitly delaying the second layer computation until the required communication has completed. This schedule is conservative but robust, because it depends only on data dependencies rather than on a fixed communication timeline. As a result, it naturally generalizes to other 2D operator pairs and to other dataflows such as IAS and LS, and can adapt to runtime variations caused by variable-length training and inference.

\begin{figure}
	\includegraphics[width=0.35\textwidth]{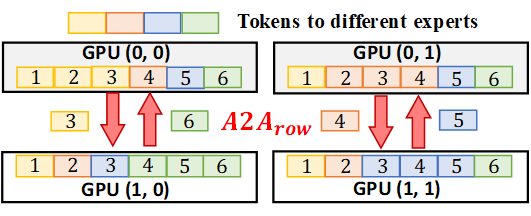}
	\centering
	\vspace{-0.3cm}
	\caption{Cross-row rebalancing of the different data batches.}
	\label{fig: LB}
	\vspace{-0.4cm}
\end{figure}

\noindent \textbf{Cross-row load balancing.}
As shown in \cref{sec: motivation/imbalance ep}, MoE models often exhibit severe load imbalance, which not only reduces the efficiency of per-row \texttt{All-to-All} communication but also makes the heaviest-loaded GPU the computation straggler. Although 2D ETP already alleviates this problem by restricting expert partitioning along the expert dimension, the residual imbalance can still significantly degrade end-to-end performance. Fortunately, as shown in Figure \ref{fig: LB}, we find that 2D ETP exposes an additional opportunity for balancing across rows. Since each row acts as an independent EP group with a different token batch, the popularity of experts can vary substantially across rows even under the same model. \system leverages this observation to rebalance hot experts across rows before the standard 2D ETP \texttt{All-to-All}. Specifically, it inserts an additional collective across GPUs in the same column, so that tokens corresponding to the hottest $R$ experts can be redistributed more evenly across rows. This reduces both communication skew and compute skew in the subsequent 2D ETP execution. Since the straggler largely holds at least one of the hottest experts, setting $R$ to 1 or 2 is sufficient in practice to effectively suppress the bottleneck without introducing excessive extra communication.

\section{Evaluation}\label{sec:evaluation}
In this section, we first present the testbed setting of our 64-GPU scale-up domain (\cref{sec: setup}).
Then, we report our end-to-end scalability, that \system can improve the training throughput with an up to \addData{$1.53\times$} speedup and reduce the training step time by up to \addData{$40.6\%$} in various scaling cases (\cref{sec: End-to-End performance}). Finally, we present the impact analysis of parallelism configurations (\cref{sec: parameter configuration}) and the modular study of \system (\cref{sec: Modular Study}).

\begin{figure*}
\centering
  \subfigure[Qwen3.]{
  \label{fig:motivation/qwen3}
  \begin{minipage}{.3\textwidth}
  \centering
    \includegraphics[scale=0.45]{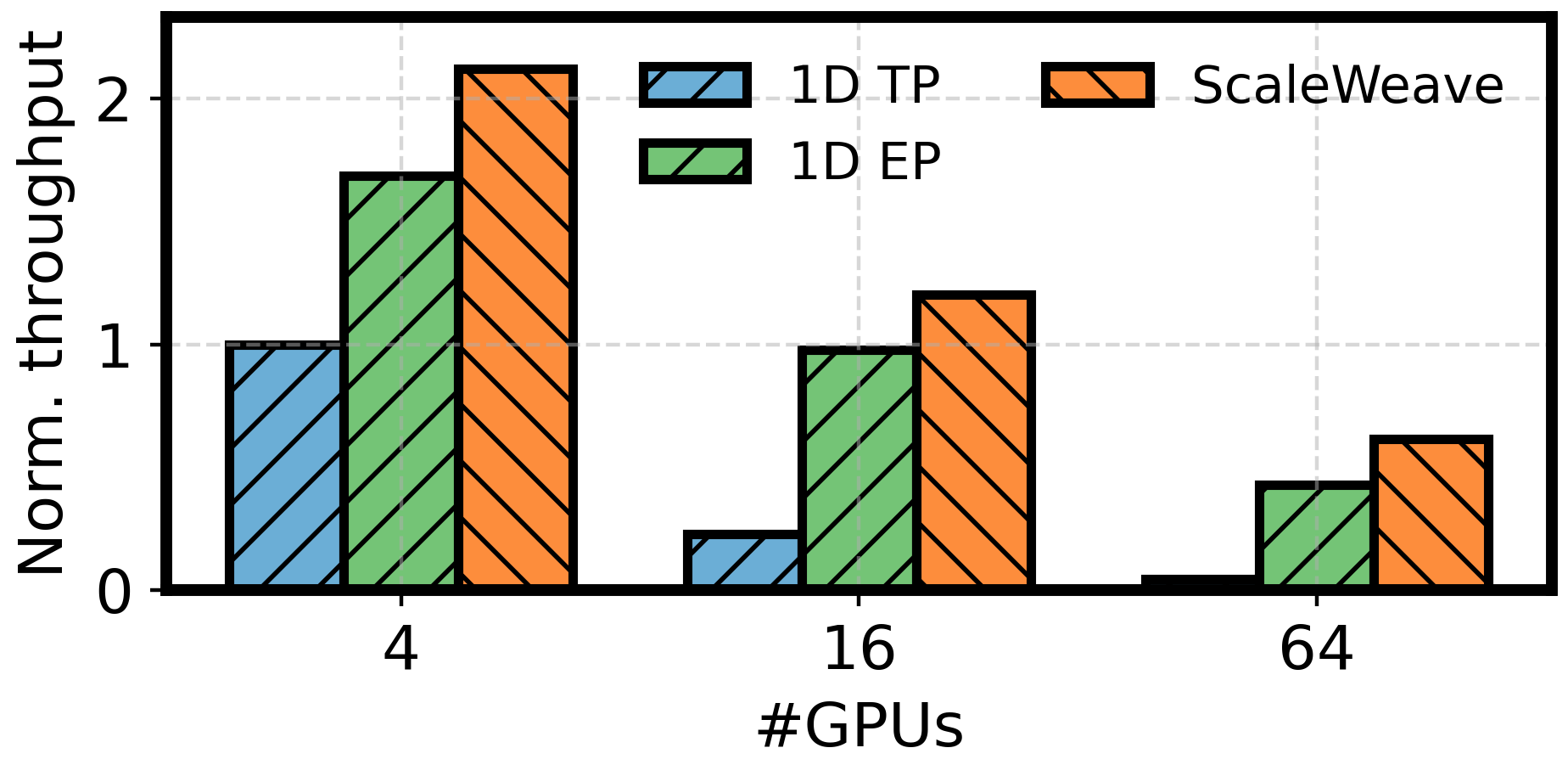}
  \end{minipage}
  }
  \subfigure[Llama-MoE.]{
  \label{fig:motivation/llama}
  \begin{minipage}{.3\textwidth}
  \centering
    \includegraphics[scale=0.45]{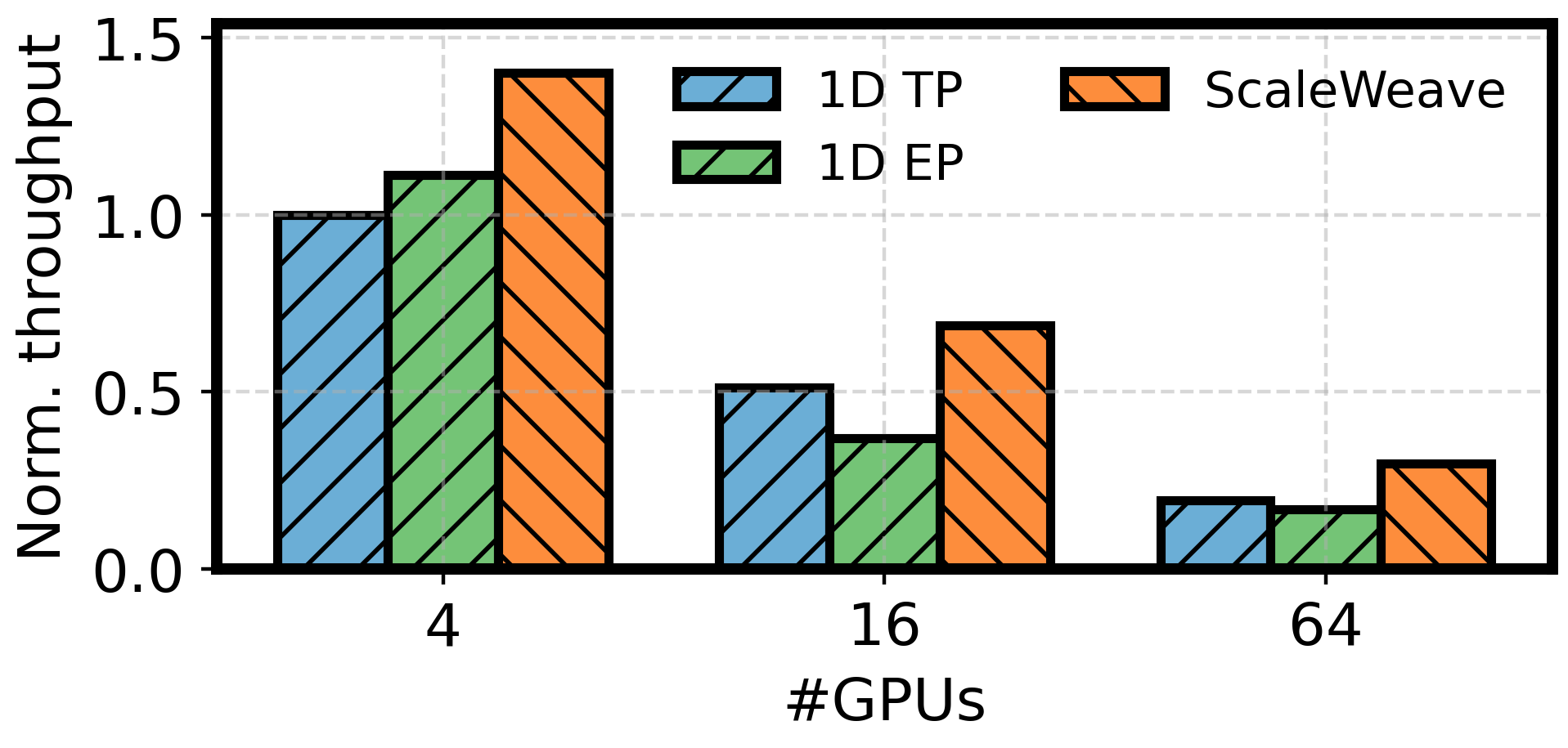}
  \end{minipage}
  }
  \subfigure[GPT.]{
  \label{fig:motivation/gpt}
  \begin{minipage}{.3\textwidth}
  \centering
    \includegraphics[scale=0.45]{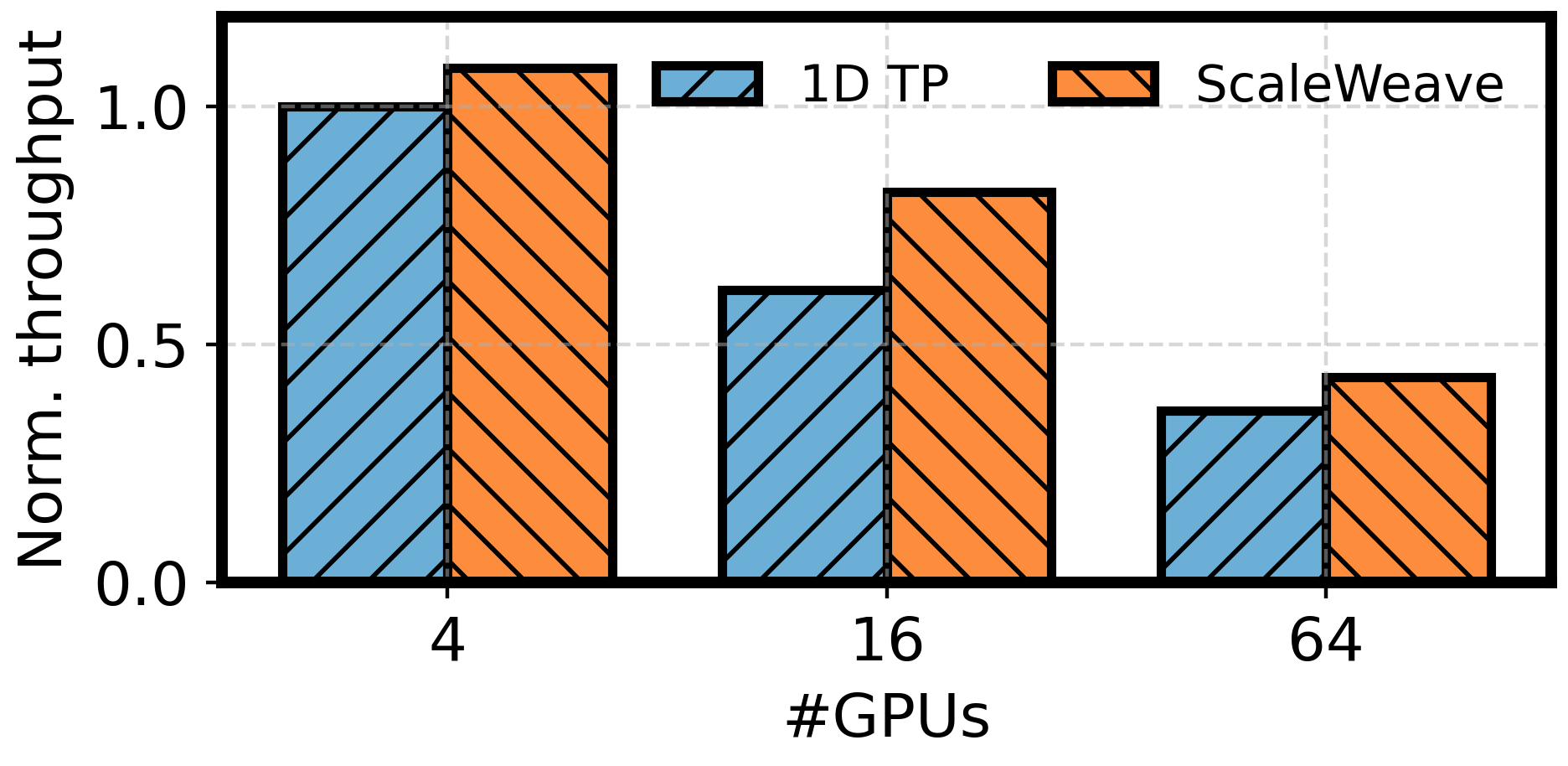}
  \end{minipage}
  }
  \vspace{-0.3cm}
   \caption{Weak scaling performance. The model size increases proportionally with the number of GPUs by increasing the hidden size and number of heads.}
  \label{fig: Weak scaling} 
  \vspace{-0.4cm}
\end{figure*}

\subsection{Experimental Setup}
\label{sec: setup}

\noindent \textbf{Scale-up domain.} To evaluate \system, we conduct LLM training experiments on a scale-up domain with 64 GPUs (HiSilicon Ascend 910 NPU)\footnote{In this paper, we refer to all the AI-specific accelerators, like NPUs in CloudMatrix, as GPUs}, provided by CloudMatrix~\cite{DBLP:journals/corr/abs-2506-12708}, a widely known superpod supporting inter-GPU high bandwidth communication. Each GPU offers a \addData{128 GB} of HBM capacity. These GPUs are interconnected by UB links, where each GPU incorporates 7 UB link ports operating at 56 GBps per lane and enabling a total of \addData{392 GBps} aggregate unidirectional bandwidth. Inside the scale-up domain, the UB link connections are organized into a two-tier Clos network through UB switches. Furthermore, every 8 GPUs and 4 Kunpeng CPUs form into a physical board (or node), where the CPUs can also connect with the GPUs via the same UB inter-connections with \addData{196 GB} of bandwidth.

\noindent \textbf{Software and adaption.} We implement \system atop Megatron~\cite{DBLP:conf/sc/NarayananSCLPKV21}, a popular LLM training framework, with its flexible parallel configs support and multiple parallel strategies. Since many frameworks like Megatron and Pytorch are primarily based on the CUDA ecosystem, we employ MindSpeed-LLM~\cite{MindSpeed} and torch-npu~\cite{pytorchnpu} as the code adapter and seamlessly run \system on CloudMatrix. The detailed software version of our evaluation environment includes npu-driver 25.3.rc1.2 and CANN 8.3.RC1.

\noindent \textbf{Models and metrics.} The models we use include Qwen-3~\cite{qwen3}, Llama~\cite{DBLP:journals/corr/LLama}, GPT~\cite{DBLP:conf/nips/gpt3} series of models, with their basic model structure but size varying from $7B$ to $32B$. These models typically represent three types of models, i.e. models with massive small experts (i.e. 128 experts), models with few large experts (i.e. 8 experts), and traditional dense models, respectively. Since our focus is to demonstrate the efficacy of two-dimensional parallelism in the scale-up domain, our baselines incorporate the mainstream parallel strategies and their combination, including 1D TP and 1D EP. The metrics in this paper include throughput (batch per second) and iteration time, over both strong and weak scaling on GPUs.

\begin{figure}
\centering
  \hspace{-0.3cm}
 \subfigure[Qwen models.]{
   \label{fig: eval/nonuni_sparse}
  \begin{minipage}{.22\textwidth}
  \centering
    \includegraphics[scale=0.32]{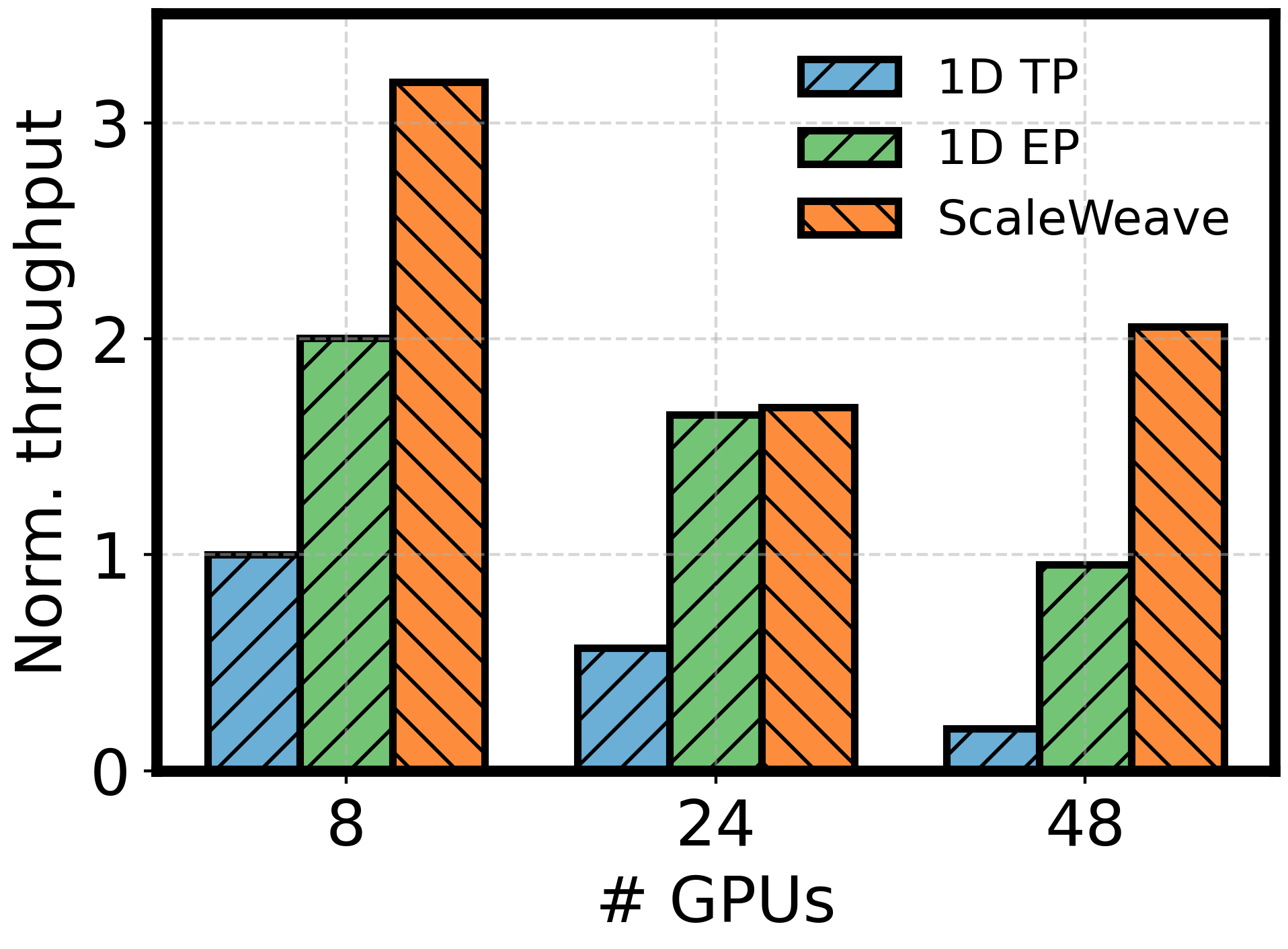}
  \end{minipage}
  }
  \subfigure[GPT models.]{
  \label{fig: eval/nonuni_dense}
  \begin{minipage}{.22\textwidth}
  \centering
    \includegraphics[scale=0.32]{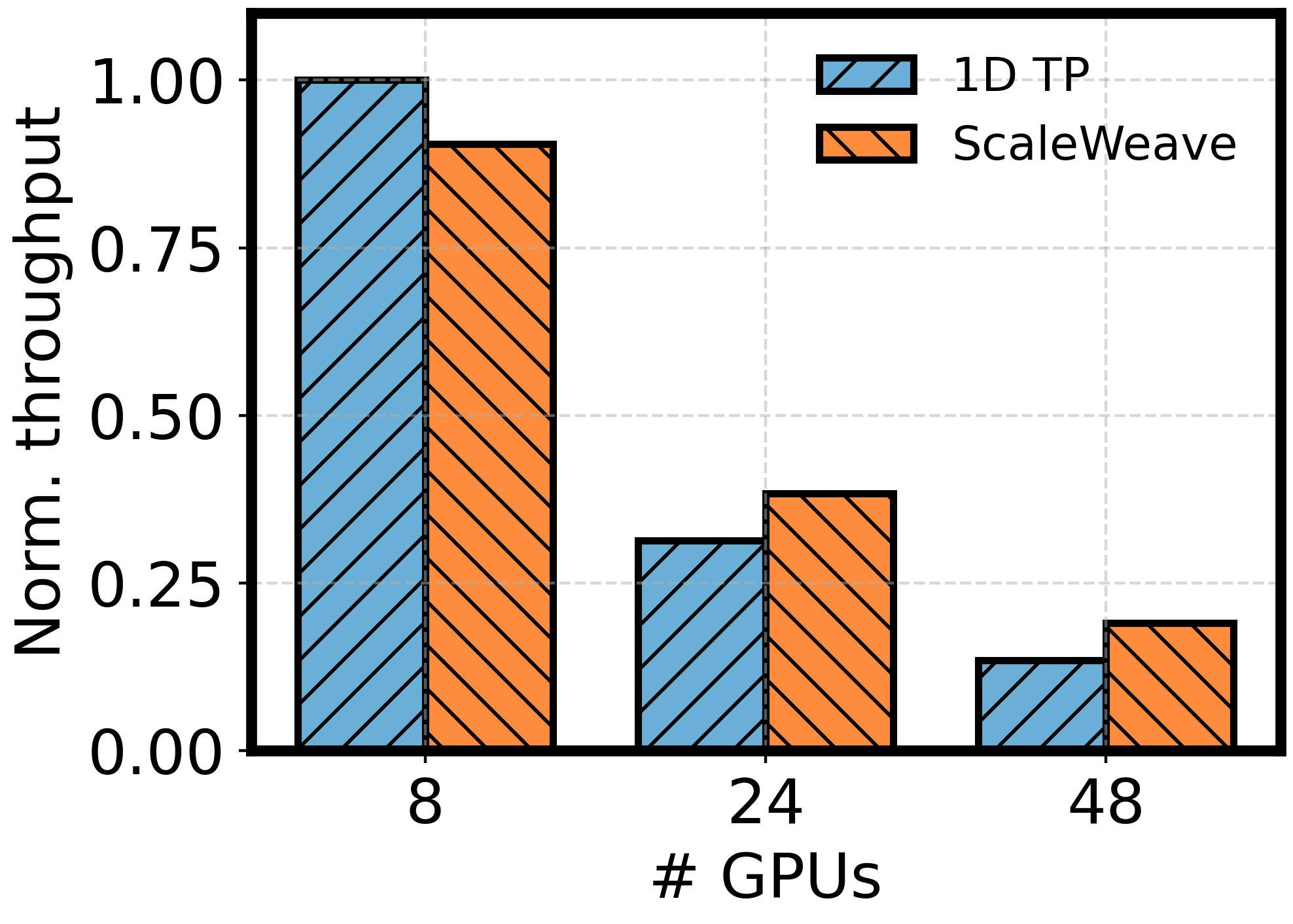}
  \end{minipage}
  }
  \vspace{-0.2cm}
  \caption{Weak scaling of sparse and dense model training over non-square GPU meshes.}
  \label{fig: nonuniform mesh} 
\vspace{-0.4cm}
\end{figure}

\subsection{End-to-end scalibility} 
\label{sec: End-to-End performance}

\noindent \textbf{Throughput over weak scaling.} We first study the end-to-end training performance of \system. Following previous studies, we conduct the weak scaling experiments by fixing the parameters per GPU. Specifically, we scale the expert immediate hidden size and head number of the attention layer proportionally with the number of GPUs. As shown in Figure \ref{fig: Weak scaling}, \system can always outperform our baseline parallelism across all the models. For Qwen3 models, 1D TP can achieve poor scalability due to its large data transmission cost. \system employs our 2D ETP that can use both a small amount of data and weight communication and achieve an up to \addData{$1.43\times$} throughput improvement compared to 1D EP. For both sparse models, i.e., Qwen3 and Llama, \system can ensure a better scalability (up to \addData{$1.53\times$}) than both EP and TP by limiting the load imbalance degree. For the dense model, \system employs 2D TP and actively adjusts the data flow and overlapping, which leads to an up to \addData{$1.34\times$} throughput improvement. Furthermore, Figure \ref{fig: nonuniform mesh} shows that this improvement trend holds for non-square GPU meshes, where \system can achieve an up to \addData{$1.15\times$} higher throughput by optimizing the 2D training configurations.

\begin{figure*}
\centering
  \subfigure[Qwen3.]{
  \label{fig:strong_qwen3}
  \begin{minipage}{.3\textwidth}
  \centering
    \includegraphics[scale=0.42]{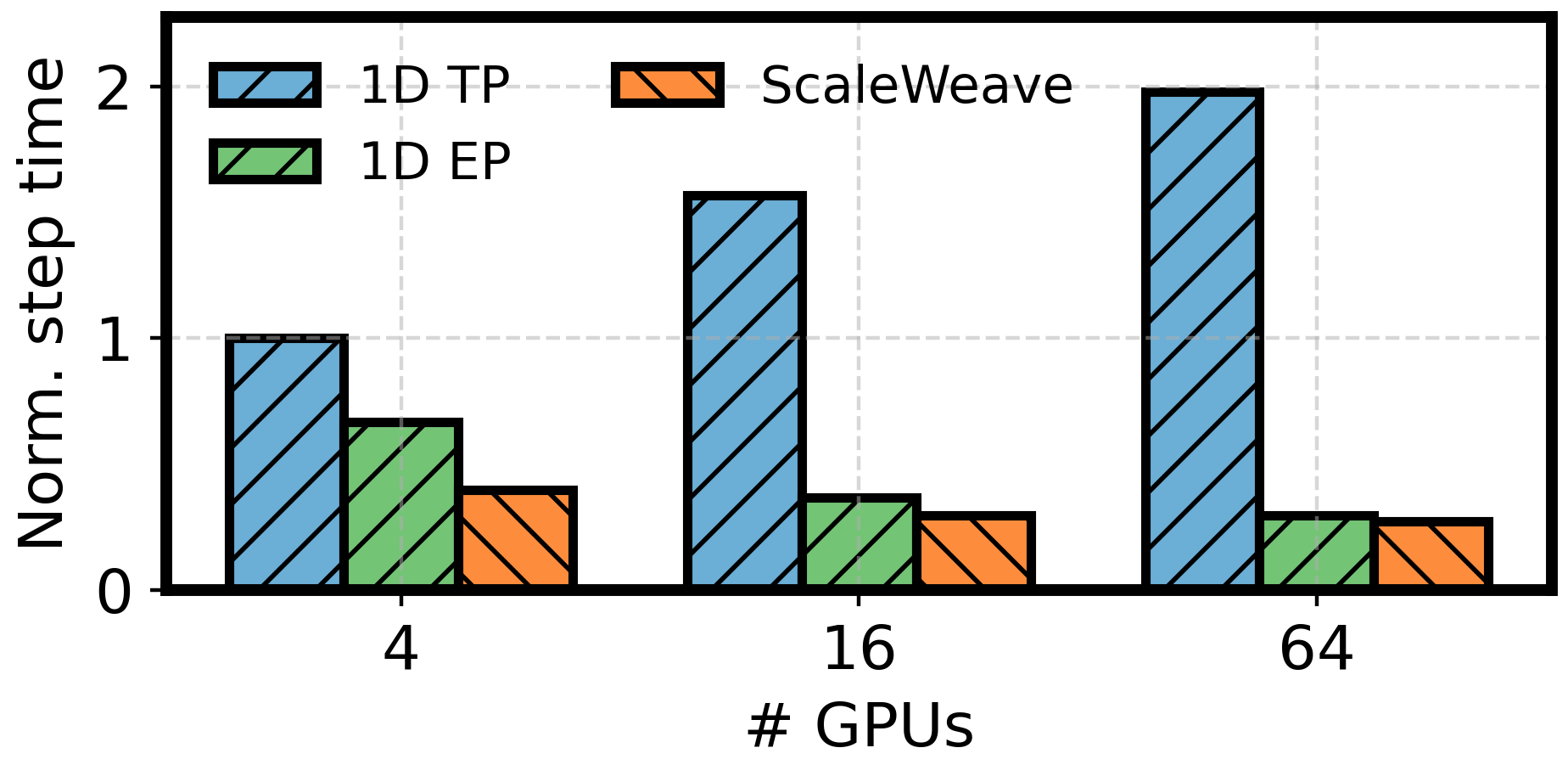}
  \end{minipage}
  }
  \subfigure[Llama-MoE.]{
  \label{fig:strong_llama}
  \begin{minipage}{.3\textwidth}
  \centering
    \includegraphics[scale=0.42]{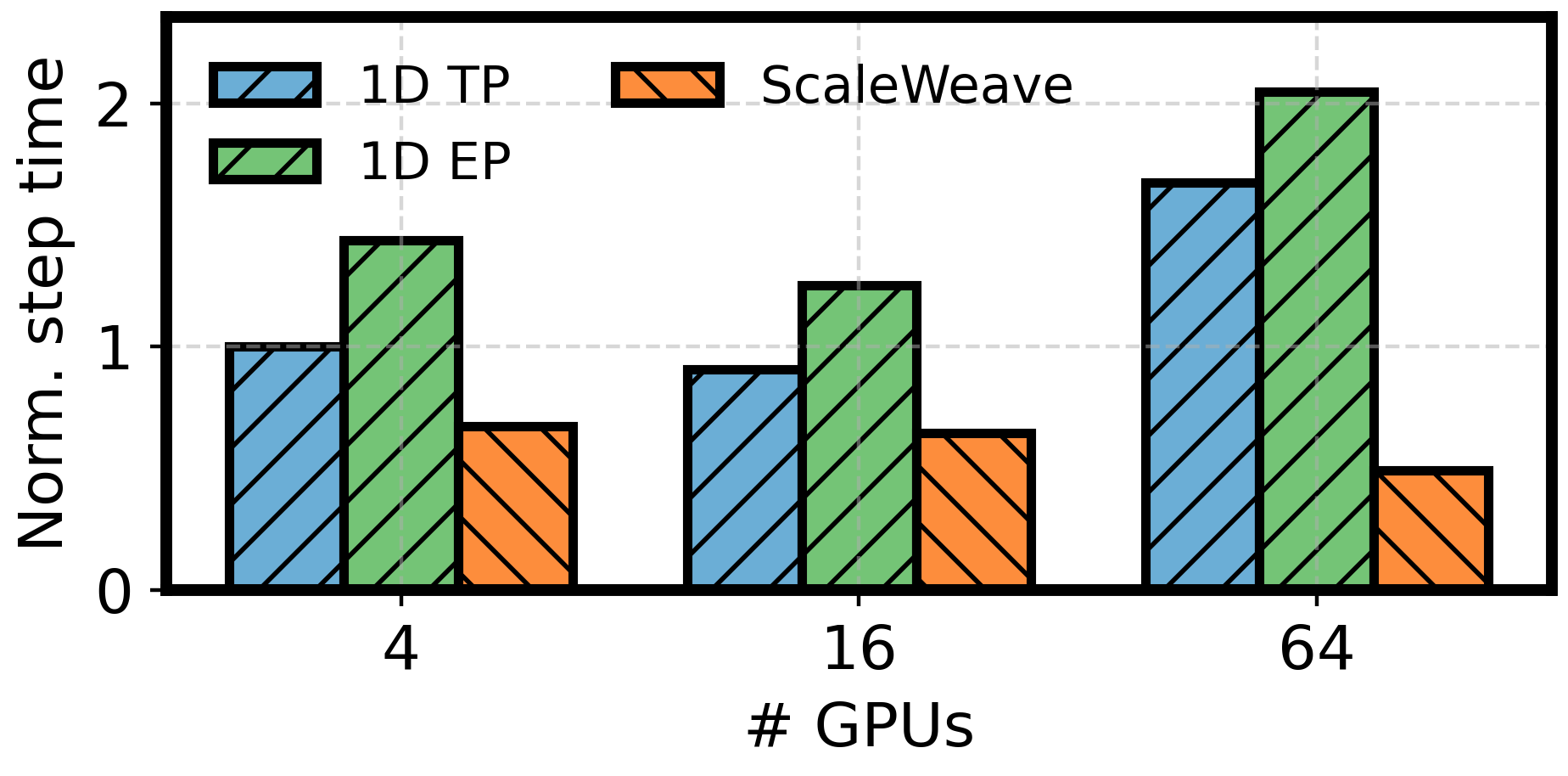}
  \end{minipage}
  }
  \subfigure[GPT.]{
  \label{fig:strong_gpt}
  \begin{minipage}{.3\textwidth}
  \centering
    \includegraphics[scale=0.42]{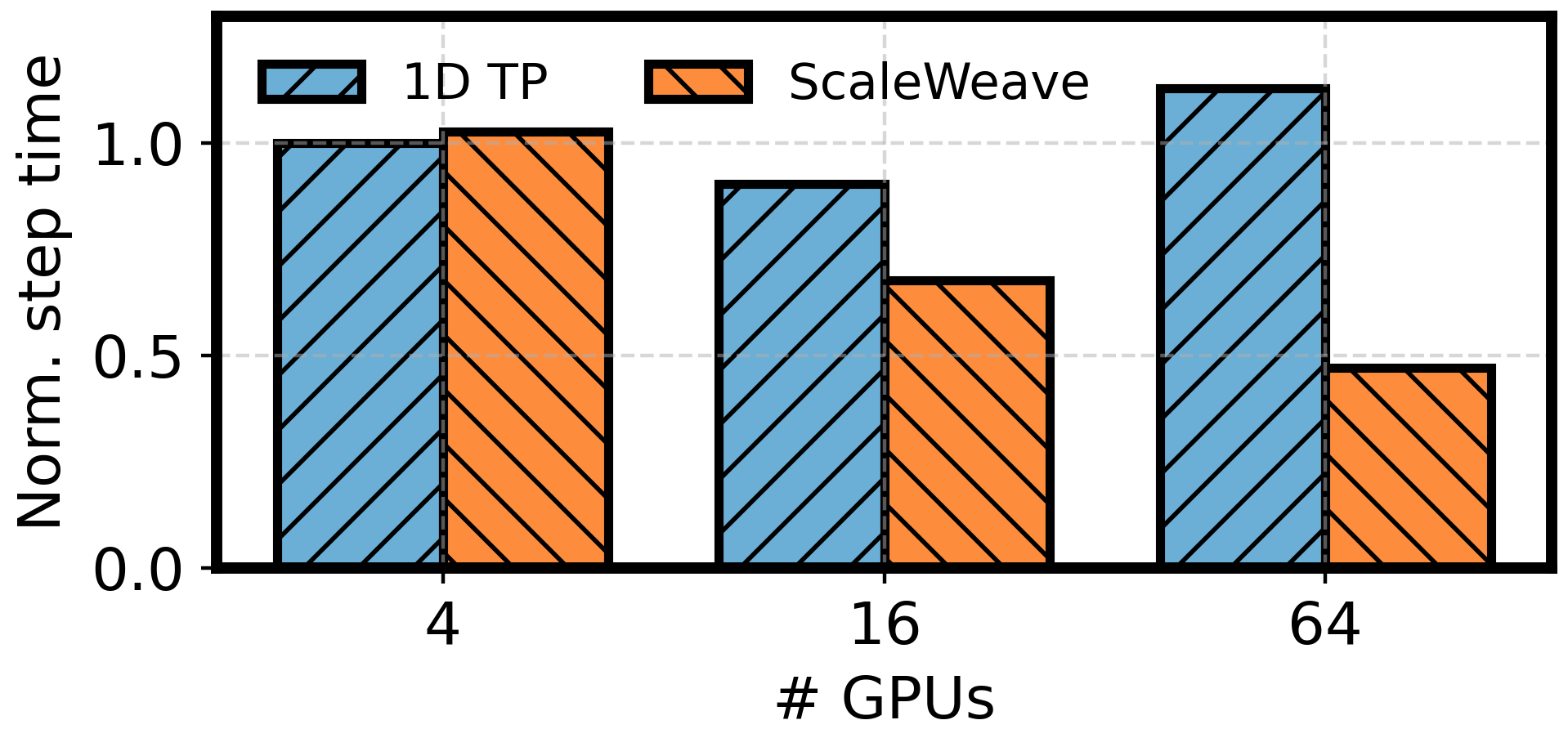}
  \end{minipage}
  }
  \vspace{-0.3cm}
   \caption{Strong scaling performance. The model and data size are fixed over all the training experiments, with only the parallel size varying.}
  \label{fig: Strong scaling} 
  \vspace{-0.4cm}
\end{figure*}

\begin{figure}
	\includegraphics[scale=0.3]{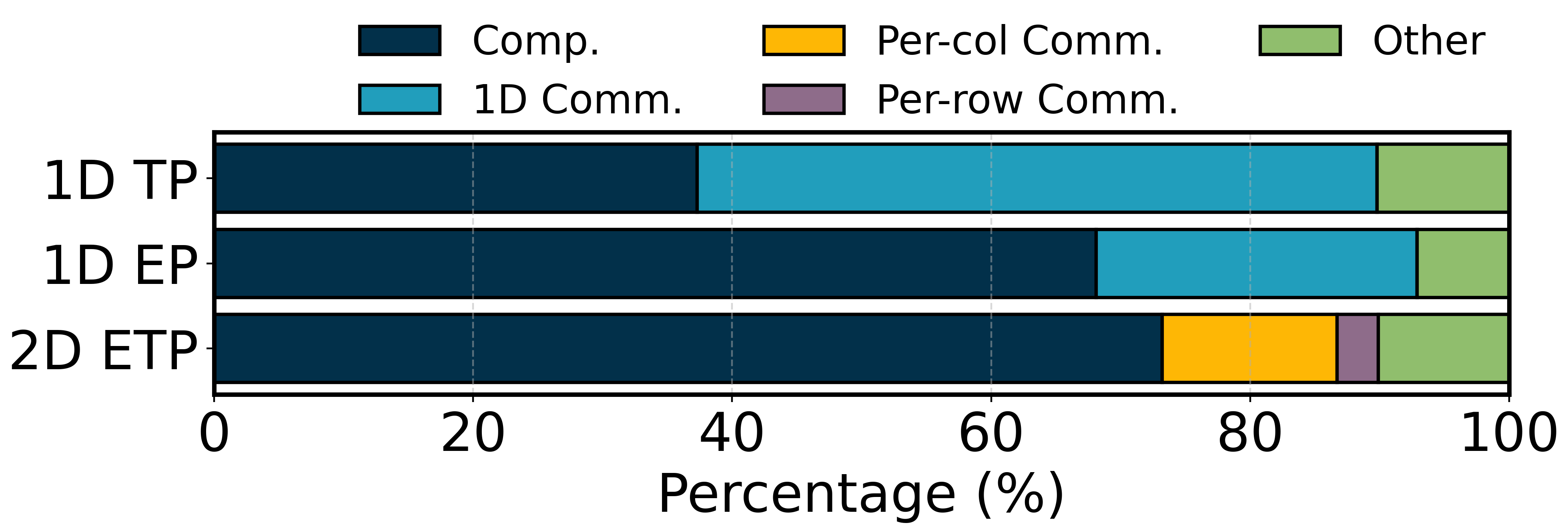}
	\centering
	\vspace{-0.3cm}
	\caption{Exposed time breakdown of a Qwen model training with 64 GPUs.}
	\label{fig: breakdown}
	\vspace{-0.4cm}
\end{figure}

\noindent \textbf{Step time over strong scaling.} We then compare the normalized step time when the overall model size and data size are fixed, i.e., strong scaling.  
We select a configuration that fits within the memory capacity
of the smallest evaluated setup (4 GPUs), ensuring that
the same workload can be executed at all scales.
As shown in Figure \ref{fig: Strong scaling}, in the large-scale-up domain, \system can reduce the training step time compared to both TP and EP. For the sparse model, we observe that both TP and EP behave poorly when the GPU count is large, since massive GPUs participate in their communication, leading to unacceptable accumulated transmission latencies. In contrast, \system can keep reducing the training time as the number of GPUs increases, with up to \addData{$70.6\%$} and \addData{$40.6\%$} time decreases compared to TP and EP, respectively. 
For the dense GPT model, ScaleWeave achieves up to a 2.39$\times$ speedup over 1D TP by reducing communication overhead.

\noindent \textbf{Step time breakdown.} To dig deeper into the communication reduction of \system, we illustrate the time breakdown of a 64-GPU Qwen3 model training in Figure \ref{fig: breakdown}. We can observe that the proportion of communication is significantly reduced compared to both 1D TP and EP. Specifically, the communication only takes \addData{16.7\%} of the time in \system, while that of 1D TP and 1D EP is \addData{52.5\%} and \addData{24.8\%}. Meanwhile, the per-column communication takes more time than per-row communication, since we overlap much of the per-row weight communication with the computation.

\subsection{Parallelism configurations}
\label{sec: parameter configuration}

\begin{figure}
\centering
  \hspace{-0.3cm}
 \subfigure[Impact of mesh size.]{
   \label{fig: eva_rcmesh}
  \begin{minipage}{.22\textwidth}
  \centering
    \includegraphics[scale=0.18]{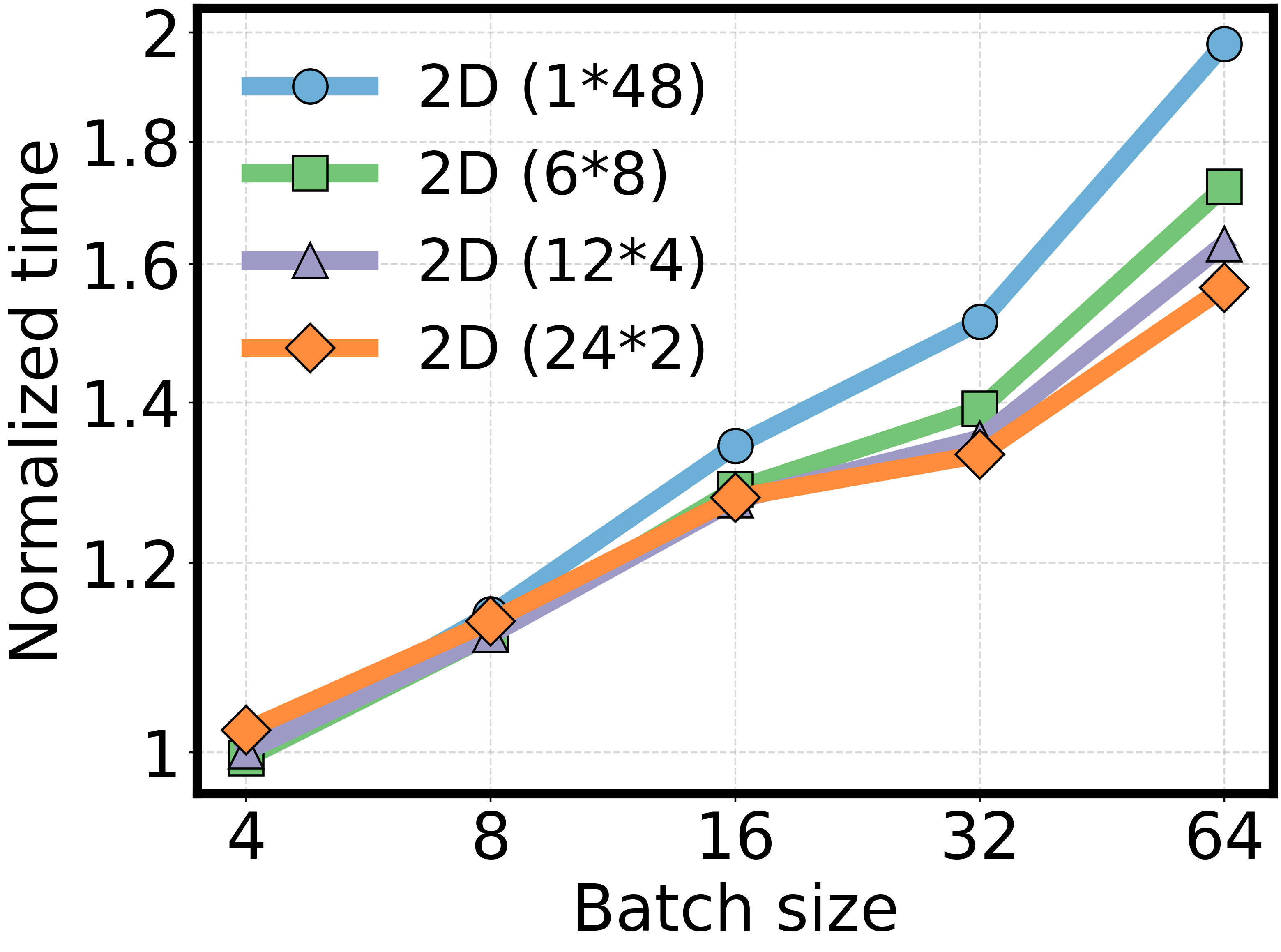}
  \end{minipage}
  }
  \subfigure[Impact of data flow.]{
  \label{fig: data_flow}
  \begin{minipage}{.22\textwidth}
  \centering
    \includegraphics[scale=0.18]{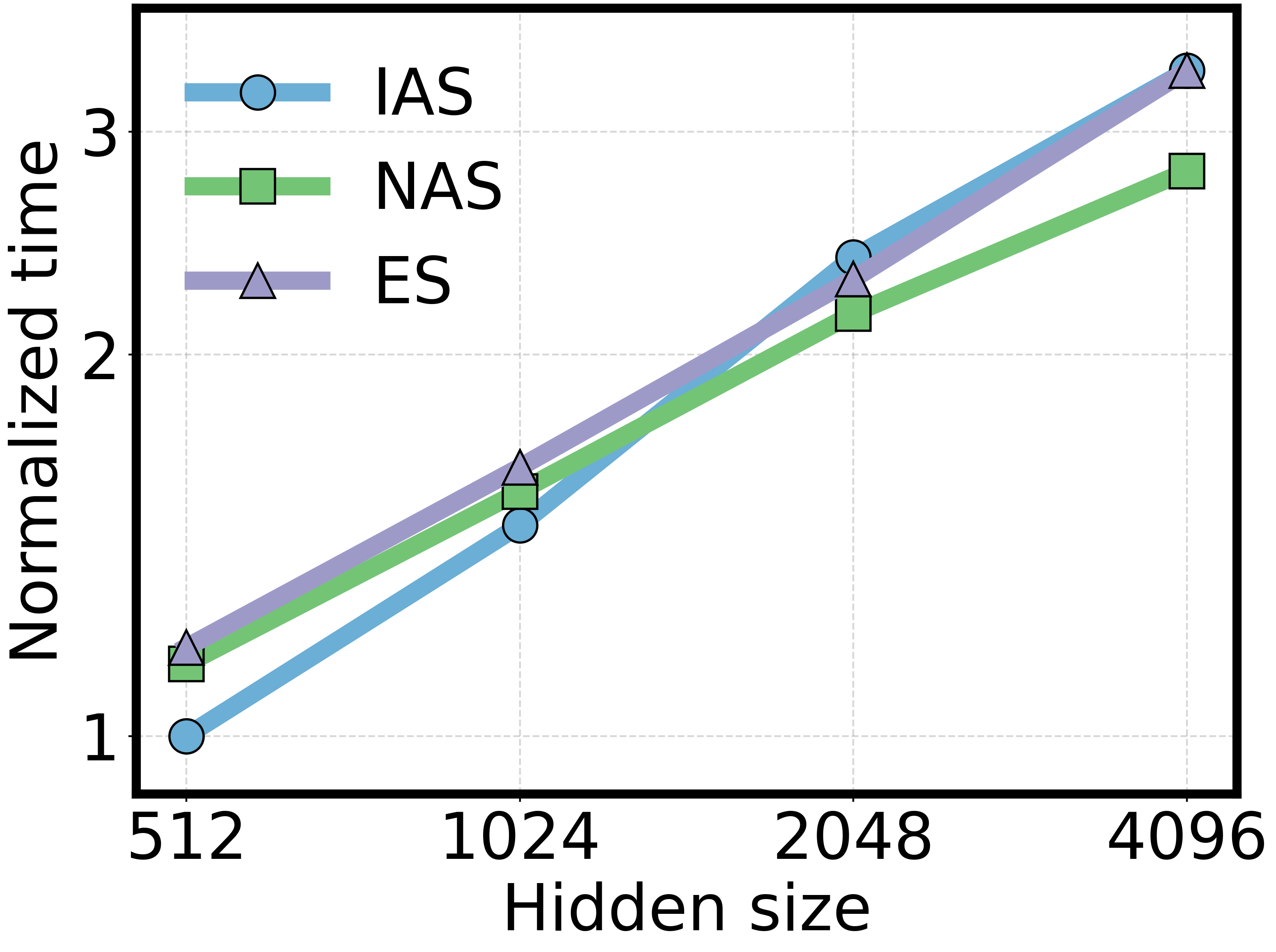}
  \end{minipage}
  }
  \vspace{-0.2cm}
  \caption{Performance over different configurations.}
  \label{fig parallelism configuration} 
\vspace{-0.4cm}
\end{figure}

\noindent\textbf{Step time across mesh sizes.} We hereby study how the mesh size impacts the 2D parallelism performance. As shown in Figure \ref{fig: eva_rcmesh}, we show 48-GPU model training when using IAS 2D ETP with different batch sizes. When the batch size is small, using a mesh with a large column size is more time-efficient. This is due to that the activation size is relatively smaller than the weight size, therefore, transmitting data is more efficient than transmitting weight per row. Conservatively, when the batch size is large, e.g. 64, the activations can be larger than the weights. As we observe, using a ($24\times2$) GPU mesh can reduce \addData{20.9\%} of the step time compared to that of a ($1\times48$) GPU mesh. \system directly computes the communication load and finds the best GPU meshes to reduce this time cost.

\noindent\textbf{Step time across data flows.} Different data flows can lead to different data to transmit, e.g. ES 2D ETP transmits only the immediate and Non-MoE activations. As shown in Figure \ref{fig: data_flow}, we increase the hidden size while keeping the MoE immediate activation size unchanged, to show the effect of different data flow. When the hidden size is small, IAS shows better performance. This can be attributed to that the Non-MoE activation is relatively smaller than both the weights and MoE immediate activations. As the hidden size increases, we can observe that the NAS shows better performance, since it only transmits MoE immediate activations and weights.

\subsection{Modular study}
\label{sec: Modular Study}

\noindent \textbf{Unified parallelism search.}
We evaluate whether ScaleWeave can efficiently explore the enlarged 2D configuration space while maintaining high-quality parallelization plans. We adapt Alpa~\cite{DBLP:conf/osdi/ZhengLZZCHWXZXG22} as the underlying planner and compare ScaleWeave with exhaustive candidate search using the same planner. As shown in Table~\ref{table: overhead of search}, ScaleWeave achieves comparable execution performance to exhaustive search, while reducing the search time by up to 32.5\%. Compared with the configuration without search, ScaleWeave further reduces forward execution time by up to 24.4\%. These results demonstrate that the communication-driven reduction policy preserves promising 2D configurations while reducing the planning overhead, enabling existing planners to support a richer family of parallel strategies.

\begin{figure}
\centering
  \hspace{-0.3cm}
 \subfigure[Communication overlapping.]{
   \label{fig: eva_overlapping}
  \begin{minipage}{.22\textwidth}
  \centering
    \includegraphics[scale=0.32]{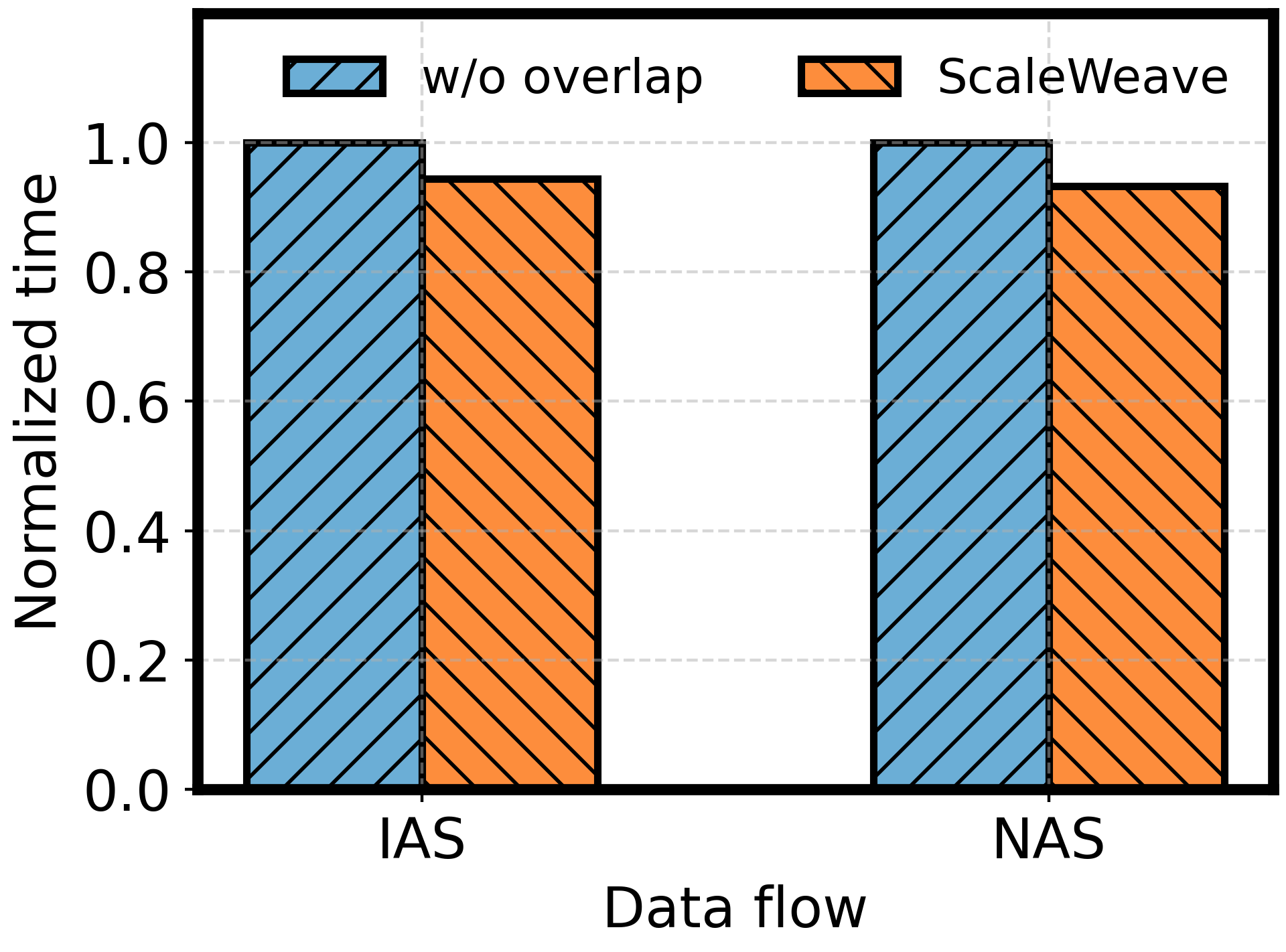}
  \end{minipage}
  }
  \subfigure[\system load balacning.]{
  \label{fig: eva_rebalance}
  \begin{minipage}{.22\textwidth}
  \centering
    \includegraphics[scale=0.32]{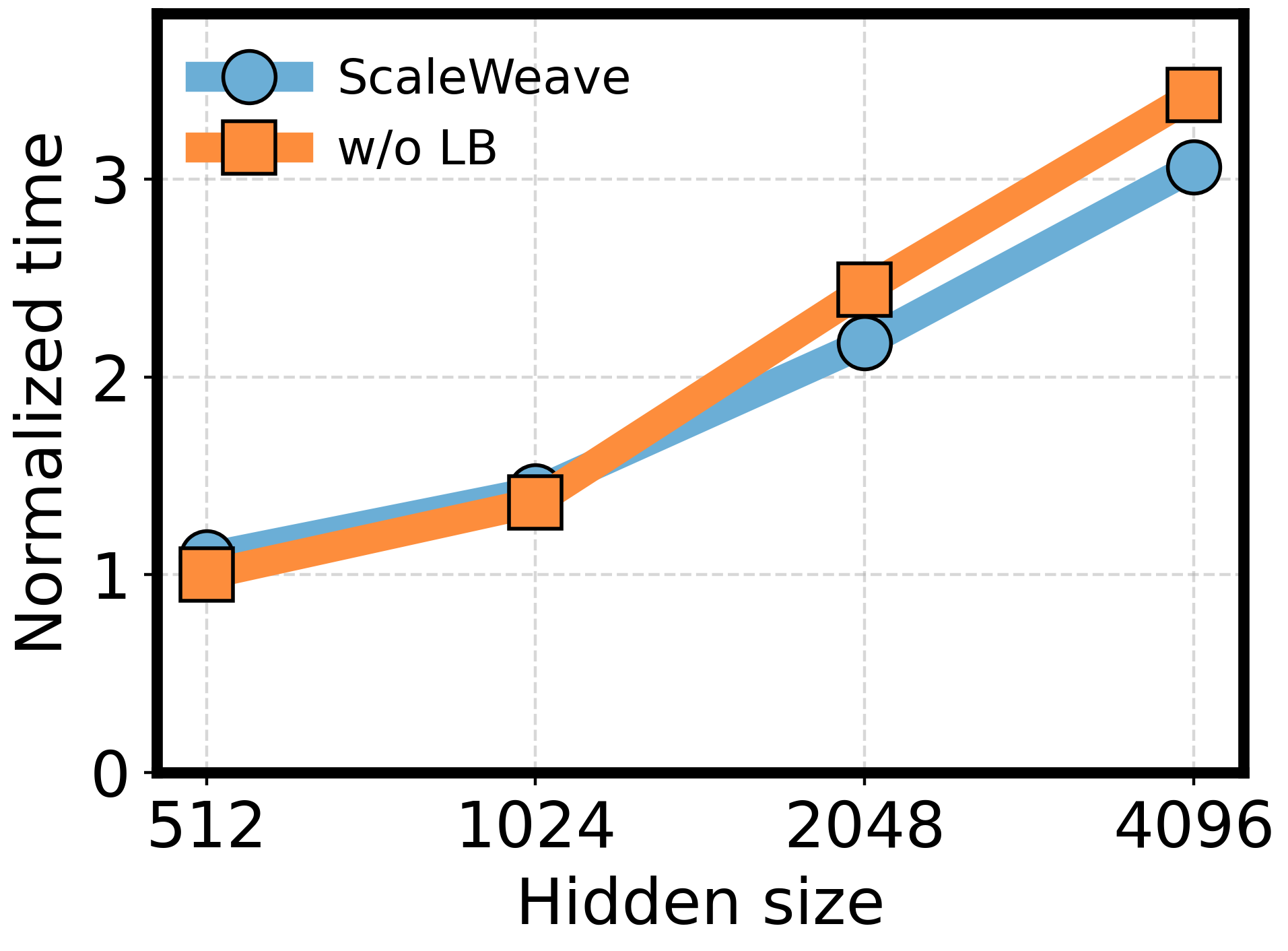}
  \end{minipage}
  }
  \vspace{-0.3cm}
  \caption{Poor scaling of TP communication.}
  \label{fig:ov rb} 
\vspace{-0.4cm}
\end{figure}

\noindent \textbf{Communication overlapping.} Figure \ref{fig: eva_overlapping} shows typically training using IAS and NAS 2D ETP with or wihtout \system communication overlapping. For IAS and NAS, \system with overlapping can reduce the step time by \addData{6.5\%} and \addData{7.3\%}, respectively. The time reduction is primarily determined by the proportion of weight transmission. Figure \ref{fig: eva_overlapping} also shows that the exposed per-row weight transmission is reduced and is much less than the per-column transmission, which demonstrates the efficacy of the communication overlapping.

\begin{table}[t]
  \centering
  \begin{tabular}{cccc}
    \toprule
    \makecell{Model \\ Type} & \makecell{Forward \\ Time} & \makecell{Search \\ Cost} & \makecell{Mechanism}\\
    \midrule
    MLP-L24 & 320.3ms & / & w/o search\\
    MLP-L24 & 261.1ms & 634.3s & Brute-force\\
    MLP-L24 & 267.1ms & 428.1s & \system\\
    \midrule
    Transformer-L12 & 585.8ms & / & w/o search\\
    Transformer-L12 & 434.9ms & 1086.1s & Brute-force\\
    Transformer-L12 & 442.5ms & 738.9s & \system\\
    \bottomrule
  \end{tabular}
  \vspace{-0.2cm}
  \caption{Automatic parallel searching on 16 GPUs.}
    \label{table: overhead of search}
\vspace{-0.4cm}
\end{table}

\noindent \textbf{Runtime per-row load balancing.} \system employs a per-row load balancing mechanism to reduce the computational imbalance across data batches. We compare the performance of load balancing with the increase of hidden size. As shown in Figure \ref{fig: eva_rebalance}, we can observe that \system per-row load balancing can generally improve the training efficiency. For example, when the hidden size is 4096, the step time is reduced by \addData{10.6\%} compared to training without load balancing. This reduction stems from that the workload of the straggler row is reduced. However, we can also observe that the load balancing shows inefficiency when the hidden size is small, since the introduced per-row \texttt{All-to-All} leads to high transmission latency. In practice, these observations hint that the per-row load balancing has great scalability and is more efficient as the data size scales.

\section{Discussion}

\noindent \textbf{Comparison with existing ETP.}
Existing ETP strategies, such as those in DeepSpeed-MoE~\cite{DBLP:journals/corr/abs-2201-05596,} and Megatron-LM~\cite{DBLP:conf/sc/NarayananSCLPKV21}, combine EP and TP to distribute experts and partition their weights across GPUs. While these strategies can reduce the memory footprint and support distributed expert computation, their communication efficiency depends on the underlying data placement and execution patterns. ScaleWeave builds upon these principles but explores a richer configuration space through 2D ETP, which supports different mesh layouts and dataflows to selectively minimize the transmission of expert weights, input activations, or intermediate activations. Rather than introducing another fixed EP and TP combination, ScaleWeave provides a unified framework to represent and optimize these configurations according to their communication costs.

\noindent \textbf{Static planning and dynamic rebalancing.}
ScaleWeave separates parallel configuration decisions from runtime workload balancing. The static planner determines the GPU mesh, tensor partitioning, and expert placement, while the runtime mechanism adjusts token distribution without modifying the selected parallel configuration. This distinction allows ScaleWeave to accommodate variations in expert popularity without repeatedly invoking the planner. Unlike dynamic expert replication or migration, our current design does not dynamically modify expert placement. Supporting such mechanisms would require additional coordination to maintain consistent expert parameters and communication layouts, which remains outside the scope of this work.

\section{Related Work}\label{sec:related_work}

\noindent \textbf{Two-dimensional parallelism for deep learning.} 
Previous work exploring two-dimensional parallelisms focuses on TP and Attention optimization. A series of studies proposes and improves the performance of 2D TP~\cite{10177476, DBLP:conf/icpp/WangXB022, DBLP:journals/corr/abs-2105-14450, 10.1145/3695053.3731077, DBLP:conf/asplos/WangWXWL024, DBLP:conf/asplos/WangWSDIHCMMZKG23}. For example, Optimus~\cite{10177476} employed distributed matrix multiplication algorithms like SUMMA~\cite{10.5555/899248} to scale 1D TP to 2D form. Meshslice~\cite{10.1145/3695053.3731077} redesigned the 2D GeMM algorithm to achieve better computation and communication overlapping for TPU systems. While \system does not focus on the kernel-level overlapping, these methods can be integrated with \system to further improve the efficiency. Meanwhile, other work designed 2D algorithms for specific computation, like Mesh-Attention~\cite{DBLP:journals/corr/abs-2512-20968}, which utilize a two-dimensional tile of computation blocks to lower the communication-to-computation ratio. Following them, \system further demonstrates the potential of 2D parallelism in the scale-up domain, and designs the 2D ETPs for novel MoE-based models.

\noindent \textbf{LLM training in the scale-up domain.} 
As scale-up domains increasingly improve hardware capabilities, previous research has focused on domain-specific optimization for scale-up domain LLM training, to better utilize the valuable resources. Some work~\cite{DBLP:journals/corr/abs-2504-06095, DBLP:conf/asplos/KumarAS25} improved the LLM training or inference performance via the large high-bandwidth GPU domain of scale-up networks. For example, NTP designs non-uniform tensor parallelism to mitigate the amplified impact of GPU failures, meanwhile, maintaining a comparable training throughput. Other studies~\cite{DBLP:conf/sigcomm/ShouLNM0JLXLCY025, 10.1145/3695053.3731077} presented optimizations tailored to specific scale-up hardware. InfiniteHBD~\cite{DBLP:conf/sigcomm/ShouLNM0JLXLCY025} orchestrated the communication of scale-up and scale-out networks to reduce the transmission cost of training, atop their OCSTrx-based architecture. Different from them, \system aims to address the inefficiency of existing intra-domain parallelism and achieve better parallel scalability, by fully utilizing the 2D scaling parallelism in general scale-up domains and evolving models.

\section{Conclusion}\label{sec:conclu}

In this paper, we show that large scale-up domains fundamentally favor 2D scaling over conventional 1D parallelism. Based on this insight, we present \system, a unified 2D scaling framework for efficient large model training. By extending 2D execution to MoE models, enabling practical configuration search, and improving runtime communication efficiency, SYSTEM makes 2D scaling a practical design point for modern scale-up domains.



{ \bibliographystyle{IEEEtran}
\bibliography{IEEEabrv, reference}}

\end{document}